\documentclass[a4paper,fleqn]{cas-sc}
\usepackage{cas-common}
\usepackage{hyperref}

\usepackage[authoryear,round]{natbib}
\usepackage{amsmath,amssymb,bm}
\usepackage{graphicx,booktabs,tabularx,array}
\usepackage{placeins}
\usepackage{url}
\hypersetup{hidelinks}


\newcolumntype{Y}{>{\raggedright\arraybackslash}X}

\newcommand{\Mw}{M_w}
\newcommand{\Rrup}{R_{\mathrm{rup}}}
\newcommand{\Vs}{V_{S30}}
\newcommand{\sS}{\phi_{\mathrm{S2S}}}
\newcommand{\sR}{\phi_{\mathrm{SS}}}
\newcommand{\figref}[1]{Figure~\ref{#1}}

\shorttitle{HGNN for regional ground-motion prediction}
\shortauthors{Xianwei Liu et~al.}

\begin{document}

\title[mode=title]{A Heterogeneous Graph Neural Network for Nonergodic
Ground-Motion Prediction: Resolving Station Response and Its
Deep-Basin Signature}

\author[1]{Xianwei Liu}[orcid=0009-0009-4460-2701]
\fnmark[1]

\author[2]{Lei Fu}

\author[3]{Reza Esfahani}

\author[3,4]{Fabrice Cotton}

\author[1]{Haiyang Zhuang}
\cormark[1]

\author[5]{Su Chen}

\author[5,2]{Xiaojun Li}

\affiliation[1]{organization={Jiangxi Provincial Key Laboratory of Traffic Infrastructure Safety, East China Jiaotong University},
  city={Nanchang},
  postcode={330013},
  country={China}}

\affiliation[2]{organization={Institute of Geophysics, China Earthquake Administration},
  city={Beijing},
  postcode={100081},
  country={China}}

\affiliation[3]{organization={GFZ Helmholtz Centre for Geosciences},
  city={Potsdam},
  postcode={14467},
  country={Germany}}

\affiliation[4]{organization={Institute of Geosciences, University of Potsdam},
  city={Potsdam},
  postcode={14467},
  country={Germany}}

\affiliation[5]{organization={Key Laboratory of Urban Security and Disaster Engineering, Ministry of Education, Beijing University of Technology},
  city={Beijing},
  postcode={100124},
  country={China}}

\fntext[fn1]{E-mail address: xianweiliu@ecjtu.edu.cn}

\cortext[cor1]{Corresponding author. E-mail address: zhuang7802@163.com}

\begin{abstract}
Nonergodic ground-motion models (GMMs) resolve the repeatable source, path and site effects that ergodic models average away, and underpin regional seismic hazard assessment. Graph neural networks (GNNs) have been used to build nonergodic GMMs from CyberShake simulations, but the contribution of the graph itself to recording-based prediction remains unclear. We propose HGNN-GMM, a heterogeneous graph neural network for ground-motion prediction. Earthquake sources and stations form two node types with separate encoders; source--site edges carry path attributes, and interstation edges pass spatial information. The model predicts peak ground acceleration (PGA), peak ground velocity (PGV) and spectral acceleration (SA) at 31 periods from 0.01 to 10~s. We use 54,619 records from 2,171 earthquakes at 83 KiK-net surface stations in and around the Kanto basin, Japan. HGNN-GMM is compared with an artificial neural network (ANN) and the empirical GMM of Zhao et al. (2016) through median-prediction accuracy, residual decomposition, standard-deviation analysis and case studies. HGNN-GMM achieves higher coefficients of determination ($R^2$), lower root-mean-square errors (RMSE) and smaller residual standard deviations than both models. Case studies show that it reproduces station-scale spatial patterns. At stations with training recordings, the period-dependent interstation response differences captured by the model correspond to regional deep sedimentary structure. A comparison with a homogeneous graph, with stations as the only node type and source and path information as input features, shows that the heterogeneous architecture better characterizes variations in station response across earthquakes. This framework provides a regionally high-resolution GMM, which can be further incorporated into regional seismic hazard and risk analysis.
\end{abstract}

\begin{highlights}
\item A heterogeneous graph neural network is developed for nonergodic ground-motion predictions.
\item Comparisons with an artificial neural network (ANN) and an empirical model confirm its strong predictive performance.
\item The graph structure captures the effects of deep basins and reduces variability between stations.
\end{highlights}


\maketitle

\section{Introduction}

Regional ground-motion models (GMMs) are an essential basis for earthquake-resistant design and seismic hazard assessment. Conventional ergodic models pool recordings from many regions and stations to estimate source, path and site scaling relationships that represent the median expectation within a tectonic environment. Repeated observations within a region, however, reveal systematic departures from these median predictions: particular source zones, propagation paths and sites repeatedly produce shaking above or below the mean prediction \citep{strasser2009sigma}. When such repeatable effects are not resolved, they are absorbed into the apparent aleatory variability of the model and inflate its standard deviation \citep{alatik2010variability,lavrentiadis2023overview}. Identifying and representing these effects is the central goal of nonergodic ground-motion modeling and a key step toward reducing uncertainty in regional seismic hazard assessment \citep{abrahamson2019hazard}.

Nonergodic models have been developed from several perspectives. Spatially varying coefficient models use geographical coordinates and Gaussian-process priors to estimate location-dependent scaling \citep{landwehr2016nonergodic}. Other formulations resolve regional path attenuation \citep{dawood2013path}, site-specific response \citep{stewart2017site} and path effects arising from three-dimensional velocity structure \citep{sung2023path}, and these terms have been combined for crustal and subduction earthquakes in Japan \citep{sung2024japan}. Such models usually characterize sites through coordinates and scalar descriptors such as the time-averaged shear-wave velocity in the upper 30~m, $\Vs$. Local response, however, is also controlled by deeper sedimentary structure: numerical simulations in Japanese basins show that basin depth contributes substantially to spatially varying site amplification \citep{sung2025simulation,xie2022basin}. The spatial correlation of shaking further depends on geological conditions and on station position relative to the rupture \citep{chen2021community}. A model representation is therefore needed that jointly organizes source information, site properties and the neighborhood relationships among stations.

Graph neural networks (GNNs) organize irregular spatial data through nodes, edges and learned neighborhood aggregation \citep{zhou2020review}. They have recently been applied widely in engineering seismology, including earthquake source characterization \citep{vandenende2020source,zhang2022source}, earthquake early warning and rapid ground-motion prediction \citep{bloemheuvel2023tiser,clements2024grapes,trappolini2025masked} and post-event ground-motion estimation \citep{schill2026postevent}. For scenario ground-motion prediction, \citet{arzabala2026nonergodic} developed a nonergodic GNN from approximately 400,000 CyberShake simulations in southern California and captured spatial variations of long-period shaking between 2 and 10~s. These studies address different tasks but share one graph design. Stations, or recording sites, are the only node type. Recorded waveforms, site attributes and, where used, source and path parameters all attach to station nodes or edges. Spatial information is exchanged only among stations. Most GNN applications in engineering seismology therefore rest on homogeneous graphs.

The homogeneous design suits inputs recorded at stations but not scenario prediction, where one earthquake description applies to every station: source properties are shared, whereas site properties vary. Replicating that shared information at every station node mixes event-shared and station-specific content, so the two cannot be separated. Heterogeneous graphs assign distinct representations to node and edge types \citep{schlichtkrull2018rgcn,wang2019han,hu2020hgt} and avoid this mixing: sources and stations become two node types with separate encoders, source--site edges carry path information, interstation edges pass spatial information, and the source representation alone conditions neighborhood aggregation. We hypothesize that this separation better captures how station response varies across earthquakes.

Building on this idea, we propose HGNN-GMM, a heterogeneous graph neural network for ground-motion prediction. The model predicts peak ground acceleration (PGA), peak ground velocity (PGV) and spectral acceleration (SA) at 31 periods from 0.01 to 10~s. We use 54,619 records from 2,171 earthquakes recorded at 83 KiK-net surface stations in the Kanto basin and surrounding region, Japan, divided by event into training, validation and test sets through magnitude-stratified random sampling. HGNN-GMM is compared with a conventional artificial neural network (ANN) and with the source-type-specific empirical GMMs of \citet{zhao2016crust,zhao2016interface,zhao2016slab} in terms of median-prediction accuracy, residual decomposition and standard deviations. A comparison of deep and shallow station pairs examines whether the model reproduces response differences associated with deep sedimentary structure, and case studies of representative earthquakes illustrate its spatial predictions. Finally, the heterogeneous graph is compared with a homogeneous graph under identical input information and training conditions to assess the role of source--site separation. The study targets prediction for new earthquakes at existing stations and provides a reference for developing regional GMMs and for applying GNNs in engineering seismology.
\section{Strong motion dataset and partition}

\begin{figure}[pos=htbp]\centering
\includegraphics[width=\linewidth,height=.75\textheight,keepaspectratio]{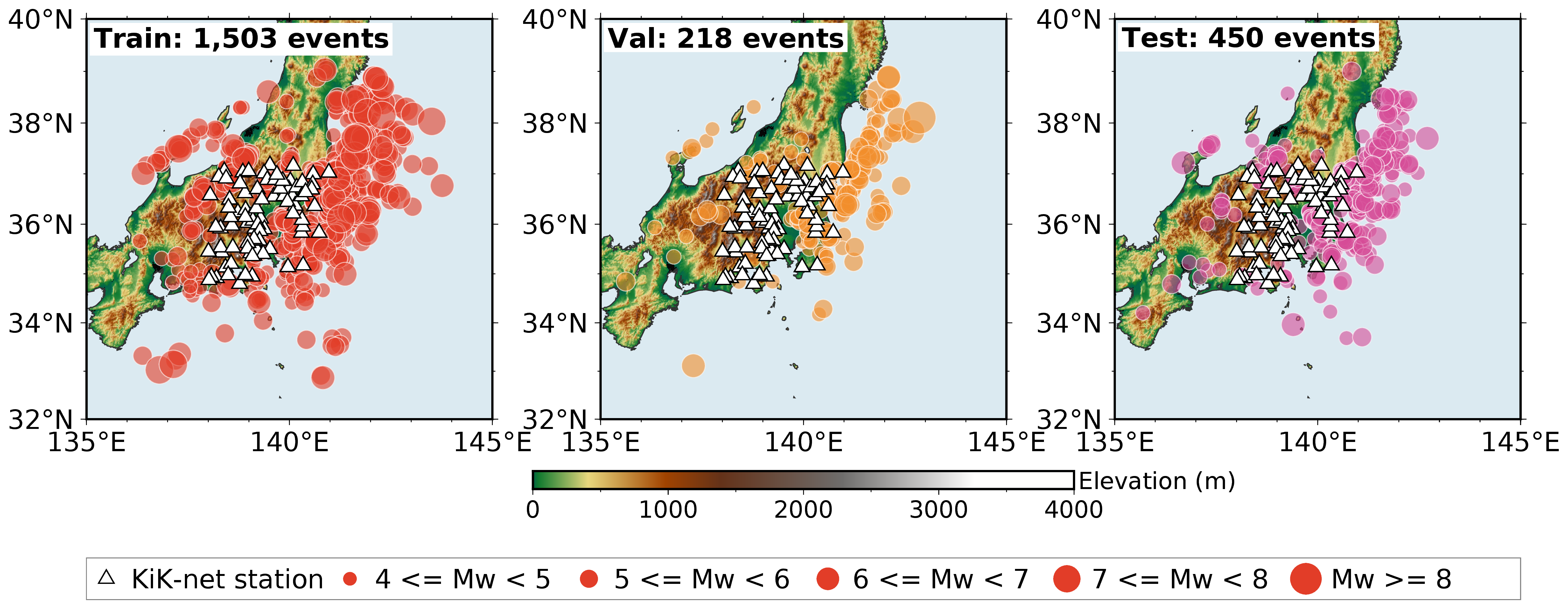}%
\caption{Station network and earthquake epicenters in the training, validation and test sets. Triangles denote the 83 KiK-net surface stations, and circle sizes denote magnitude classes. The training, validation and test sets contain 1,503, 218 and 450 earthquakes, respectively.}\label{fig:region}\end{figure}

The ground-motion data are drawn from the harmonized KiK-net flatfile of \citet{loviknes2026flatfile}, and station information is taken from the site database of OpenAmp \citep{zhu2021site, zhu2026openamp}. We use surface recordings at 83 KiK-net stations in the Kanto basin and surrounding region, Japan, within $138$--$142^{\circ}$E and $34$--$38^{\circ}$N. \figref{fig:region} shows this network together with the epicenters of the three subsets: the stations are confined to the Kanto region, whereas epicenters extend across central Honshu and offshore, and each subset samples the same region. Earthquakes are retained if they have $\Mw\geq4$, source depth $0\leq h<70$~km and known focal mechanisms, and records are retained if the rupture distance satisfies $0<\Rrup\leq300$~km and the required source, site and intensity-measure values are available. Epicenters may lie outside the station region. Earthquakes of multiple tectonic source types are modeled jointly.

\begin{figure}[pos=htbp]\centering
\includegraphics[width=\linewidth,height=.75\textheight,keepaspectratio]{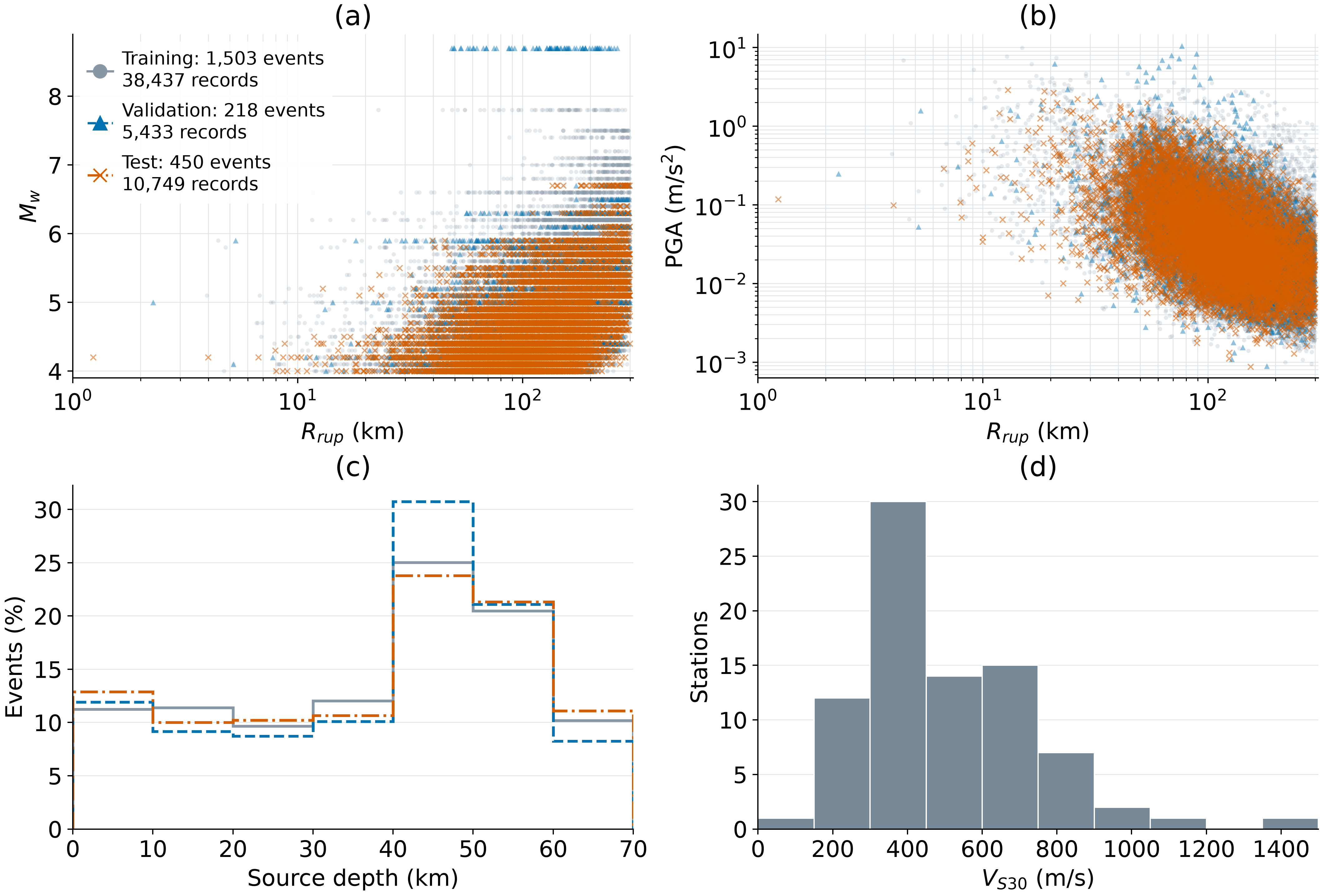}%
\caption{Distribution of the dataset. (a) Magnitude ($M_w$) versus rupture distance ($R_{rup}$) and (b) PGA versus $R_{rup}$ for all 54,619 records, colored by subset. (c) Source-depth distribution of earthquakes in each subset, normalized within the subset. (d) $\Vs$ distribution of the 83 stations.}\label{fig:database}\end{figure}

The final dataset contains 54,619 records from 2,171 earthquakes between 2000 and 2025. Moment magnitudes range from 4.0 to 8.7 and source depths from 0 to 69~km, and most records lie at rupture distances of 30--300~km (\figref{fig:database}). Station $\Vs$ values range from 102 to 1,433~m/s and cover soft-soil to rock conditions. Each record provides PGA, PGV and RotD50 SA at 31 periods from 0.01 to 10~s, where RotD50 is the median response over all horizontal rotation angles \citep{boore2010orientation}. PGA and SA are expressed in m/s$^2$ and PGV in m/s, and all intensity measures are modeled as natural logarithms.

Records are partitioned by earthquake, so all records from one event belong to the same subset. Earthquakes are divided into training, validation and test sets by magnitude-stratified random sampling, yielding 1,503, 218 and 450 earthquakes with 38,437, 5,433 and 10,749 records, respectively. The test fraction decreases from 25\% in the lowest magnitude bin to 5\% in the highest, retaining most of the scarce large earthquakes for model development; the realized allocation is shown in Supplementary Figure~\ref{S-fig:allocation}, and the evaluation subsets used below are listed in Supplementary Table~\ref{S-tab:data}.

\FloatBarrier
\section{Methodology}\label{sec:methods}

\subsection{Heterogeneous graph construction}

\begin{figure}[pos=t]\centering\includegraphics[width=\linewidth,height=.69\textheight,keepaspectratio]{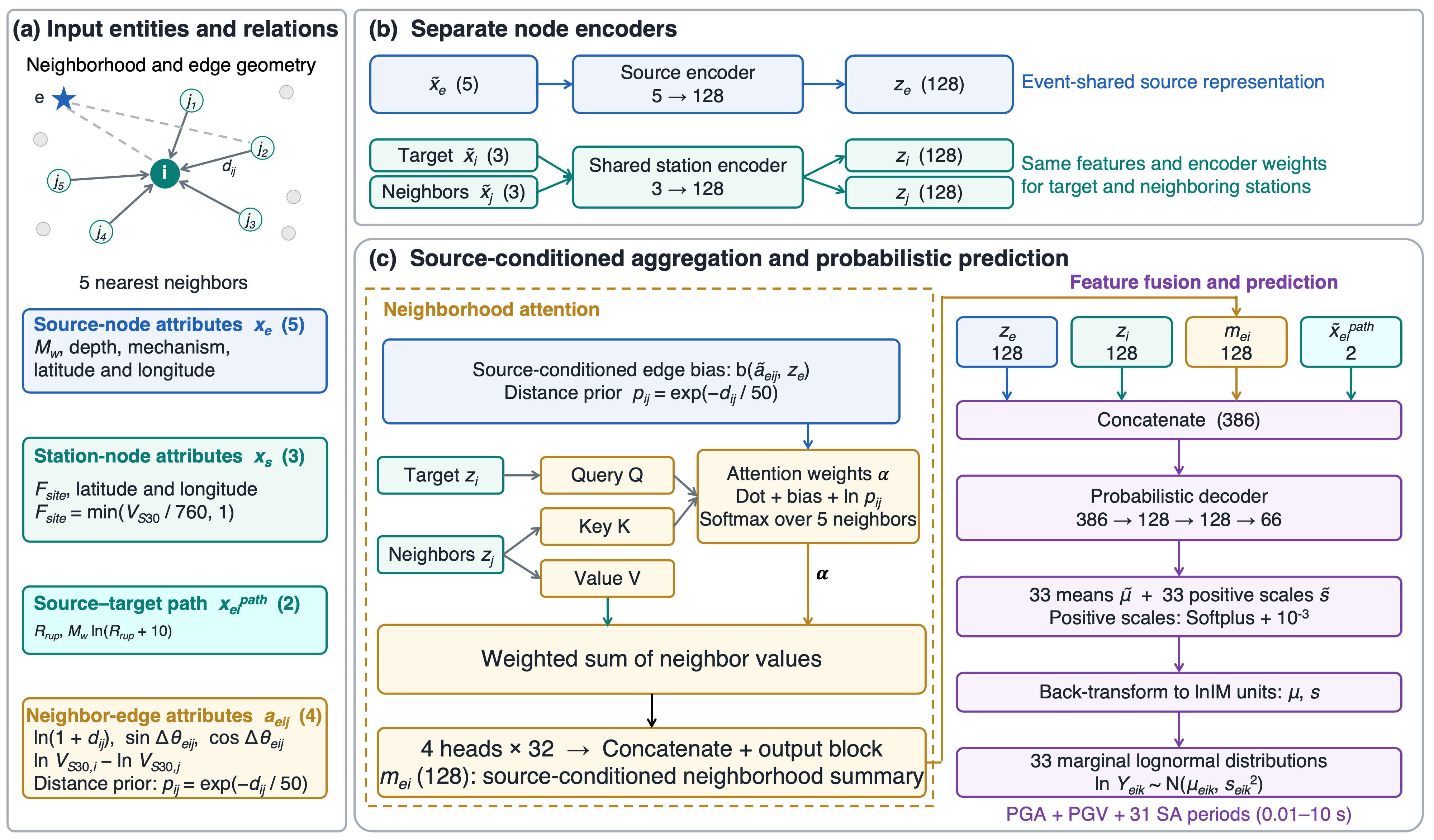}\caption{Architecture of HGNN-GMM. (a) Input entities and relations, with source-node attributes $\bm x_e$, station-node attributes $\bm x_s$, source--target path features $\bm x^{\mathrm{path}}_{ei}$ and neighbor-edge attributes $\bm a_{eij}$. Each target station $i$ receives information from its five nearest neighbors $j_1$--$j_5$. (b) Separate encoders map standardized attributes to $\bm z_e$, $\bm z_i$ and $\bm z_j$; the site encoder shares weights across target and neighboring stations. (c) The query $\bm Q_i$ comes from $\bm z_i$, while the key $\bm K_j$ and value $\bm V_j$ come from $\bm z_j$. The bias $\bm b(\tilde{\bm a}_{eij},\bm z_e)$ and distance prior $p_{ij}$ condition attention weights $\alpha$. Four-head aggregation produces the 128-dimensional neighborhood summary $\bm m_{ei}$, which is concatenated with $\bm z_e$, $\bm z_i$ and $\tilde{\bm x}^{\mathrm{path}}_{ei}$ before decoding. The standardized means $\tilde{\bm\mu}_{ei}$ and positive scales $\tilde{\bm s}_{ei}$ are transformed back to natural-log units to define 33 marginal lognormal distributions. Tildes denote standardized quantities; repeated symbols across panels denote the same inputs or representations.}\label{fig:framework}\end{figure}

For each earthquake, we construct a heterogeneous graph with two node types (source $e$ and station $s$) and two edge types (source--site and interstation neighborhood) (\figref{fig:framework}a). The source node has five attributes, denote as $\bm x_e$ ($\Mw$, $Depth$, $FM$, epicentral latitude and longitude), in which $FM$ is coded as 0, 1 and 2 for normal, reverse and strike-slip faulting, respectively. The station node has three attributes $\bm x_s$ ($F_{\mathrm{site}}$, station latitude and longitude), in which the site parameter $F_{\mathrm{site}}=\min(\Vs/760,1)$ \citep{liu2025hsl}. For a target station $i$ and a neighboring station $j$, these are written $\bm x_i$ and $\bm x_j$, respectively.

A source--site edge $(e,i)$ connects the source to each target station and carries the path features $\bm x^{\mathrm{path}}_{ei}=[\Rrup,\,\Mw\ln(\Rrup+10)]$. Interstation neighborhood edges $(j\rightarrow i)$ connect each target station to its five nearest stations among the 83 stations, excluding itself. \citet{arzabala2026nonergodic} connected each CyberShake site to its seven nearest neighbors; we use five because the station network is sparser. Each neighborhood edge has four attributes $\bm a_{eij}$: $\ln(1+d_{ij})$, $\sin\Delta\theta_{eij}$, $\cos\Delta\theta_{eij}$ and $\ln V_{S30,i}-\ln V_{S30,j}$ \citep{schill2026postevent}. Here $d_{ij}$ is the interstation distance in kilometers, and $\Delta\theta_{eij}=\theta_{ei}-\theta_{ej}$ is the difference between source-to-target and source-to-neighbor azimuths. Neighboring stations contribute only their static attributes and therefore participate even when they did not record the earthquake.

Source attributes, path features, edge attributes and log intensity measures are standardized using the means and standard deviations of the training set. Station attributes are standardized using those of the 83 stations. Following \figref{fig:framework}, a tilde denotes a standardized quantity: $\tilde{\bm x}_e$, $\tilde{\bm x}_i$, $\tilde{\bm x}_j$, $\tilde{\bm x}^{\mathrm{path}}_{ei}$ and $\tilde{\bm a}_{eij}$. The distance prior $p_{ij}$ is calculated from the original interstation distance.

\subsection{Network architecture}

Standardized source and station attributes are mapped to 128-dimensional representations by separate encoders,
\begin{equation}
 \bm z_e=f_E(\tilde{\bm x}_e),\qquad
 \bm z_i=f_S(\tilde{\bm x}_i),\qquad
 \bm z_j=f_S(\tilde{\bm x}_j),
\end{equation}
each consisting of a linear transform, layer normalization and a rectified linear unit (ReLU). The source representation $\bm z_e$ is shared across all target stations for the same earthquake. The station encoder uses the same weights for target and neighboring stations (\figref{fig:framework}b).

Neighborhood attention constructs the source-conditioned neighborhood summary $\bm m_{ei}$ (\figref{fig:framework}c). It uses four heads with head dimension $d_h=32$. The query $\bm Q_i$ is projected from $\bm z_i$, and the key $\bm K_j$ and value $\bm V_j$ are projected from $\bm z_j$. Each projection maps 128 dimensions to 128 dimensions, split into four heads; the head-$a$ vectors are $\bm Q_i^{(a)}$, $\bm K_j^{(a)}$ and $\bm V_j^{(a)}$. The attention weight for head $a$ is
\begin{equation}
 \alpha^{(a)}_{eij}=\operatorname{softmax}_{j\in\mathcal N_i}
 \left[\frac{\bm Q_i^{(a)\top}\bm K_j^{(a)}}{\sqrt{d_h}}
       +b_a(\tilde{\bm a}_{eij},\bm z_e)+\ln p_{ij}\right],
 \label{eq:attention}
\end{equation}
where $\mathcal N_i$ denotes the five neighbors of station $i$ and softmax normalizes weights separately for each head. The edge-bias network $\bm b(\tilde{\bm a}_{eij},\bm z_e)$ takes the four standardized edge attributes and the source representation as input, with 64 hidden units and ReLU, and returns four scalar biases; $b_a$ is the component for head $a$. This term makes aggregation earthquake dependent: the same neighbors receive different weights for different earthquakes. The distance prior $p_{ij}=\exp(-d_{ij}/50)$ downweights distant neighbors. The 50~km scale follows \citet{schill2026postevent}, who found that stations beyond 50~km provide little information, consistent with the weak spatial correlation of ground motion at such distances \citep{loth2013cross}.

The weighted neighbor values are summed within each head, concatenated and passed through an output block $f_O$ to form the neighborhood summary
\begin{equation}
 \bm m_{ei}=f_O\!\left(\mathop{\Big\Vert}\limits_{a=1}^{4}\,\sum_{j\in\mathcal N_i}\alpha^{(a)}_{eij}\,\bm V^{(a)}_j\right),
\end{equation}
where $\Vert$ denotes concatenation. The output block comprises a $128\rightarrow128$ linear transform, layer normalization and ReLU. A single aggregation layer is used. Station representations $\bm z_i$ and $\bm z_j$ depend only on station attributes and are independent of the earthquake; attention weights depend on the source and relative geometry. Thus $\bm m_{ei}$ varies with earthquake $e$ and target station $i$.

Feature fusion concatenates $\bm z_e$, $\bm z_i$, $\bm m_{ei}$ and the standardized path features $\tilde{\bm x}^{\mathrm{path}}_{ei}$, giving $128+128+128+2=386$ dimensions. The probabilistic decoder outputs the standardized means and positive scales of the 33 log intensity measures,
\begin{equation}
 [\tilde{\bm\mu}_{ei},\,\tilde{\bm s}_{ei}]
 =g\!\left(\bm z_e,\bm z_i,\bm m_{ei},\tilde{\bm x}^{\mathrm{path}}_{ei}\right).
\end{equation}
Its architecture is $386\rightarrow128\rightarrow128\rightarrow66$. The first hidden layer uses layer normalization, ReLU and dropout of 0.12; the second uses ReLU. The final linear layer returns 33 means $\tilde{\bm\mu}_{ei}$ and 33 raw scale parameters $\bm\rho_{ei}$; the positive scale transform is $\tilde s_{eik}=\ln[1+\exp(\rho_{eik})]+10^{-3}$.

\subsection{Probabilistic output and training}

Let $\bar y_k$ and $\varsigma_k$ be the training-set mean and standard deviation of $\ln Y_{eik}$. The predicted parameters in natural-log units are
\begin{equation}
 \mu_{eik}=\bar y_k+\varsigma_k\tilde\mu_{eik},\qquad
 s_{eik}=\varsigma_k\tilde s_{eik}.
\end{equation}
The model defines 33 marginal lognormal distributions,
\begin{equation}
 \ln Y_{eik}\sim\mathcal N(\mu_{eik},s_{eik}^{2}),
\end{equation}
with median $\exp(\mu_{eik})$ and marginal 95\% prediction interval $\exp(\mu_{eik}\pm1.96s_{eik})$. The outputs comprise PGA, PGV and SA at 31 periods from 0.01 to 10~s.

The training objective is Gaussian negative log likelihood (NLL) in standardized space, averaged over records and $N_{\mathrm{IM}}=33$ outputs within each earthquake and then equally over earthquakes:
\begin{equation}
 \mathcal L=\frac{1}{|\mathcal B|}\sum_{e\in\mathcal B}
 \frac{1}{n_eN_{\mathrm{IM}}}\sum_{i=1}^{n_e}\sum_{k=1}^{N_{\mathrm{IM}}}
 \left[\frac12\ln(2\pi)+\ln\tilde s_{eik}
 +\frac{(\tilde y_{eik}-\tilde\mu_{eik})^2}{2\tilde s_{eik}^{2}}\right].
\end{equation}
NLL in natural-log units is obtained by adding the constant $N_{\mathrm{IM}}^{-1}\sum_{k}\ln\varsigma_k$.

We use the Adam optimizer with a learning rate of $4\times10^{-4}$, weight decay of $10^{-4}$, gradient-norm clipping at 2 and batches of 96 earthquakes, drawing 2,470 earthquake samples from the training set in each epoch. The validation NLL is used for model selection and early stopping with a patience of 40 epochs. Each model is trained independently with three random seeds; HGNN-GMM stopped after 116--139 epochs and the ANN after 415--545 epochs (Supplementary Table~\ref{S-tab:training} and Figure~\ref{S-fig:training}). Reported scores are averages over the three runs. Predictions are not averaged.

\subsection{Reference models}

The ANN is a conventional fully connected feedforward network that uses the same five source attributes, three target-station attributes and two path features as HGNN-GMM. Its architecture is $10\rightarrow128\rightarrow128\rightarrow128\rightarrow66$, with ReLU and dropout of 0.12 after each hidden layer. It uses the same probabilistic output, optimizer and early-stopping rule as HGNN-GMM.

As an empirical reference, the shallow-crustal, interface, intraslab and upper-mantle equations of \citet{zhao2016crust,zhao2016interface,zhao2016slab} are applied according to the tectonic class of each earthquake, using the OpenQuake engine \citep{pagani2014openquake}. Inputs are $\Mw$, $\Rrup$, depth to the top of rupture $Z_{\mathrm{tor}}$, rake and $\Vs$. The Zhao models do not provide PGV, extend only to 5~s and are based on the geometric mean of the two horizontal components rather than RotD50. Each equation also applies only within its published magnitude, depth and distance ranges and requires a known tectonic class, which removes most test events. Comparisons with the Zhao models are therefore restricted to the common subset in which all four equations apply, comprising 36 test earthquakes, 742 records and 26 intensity measures. Implementation details and the applicable ranges are given in Supplementary Section~\ref{S-sec:S-zhao} and Table~\ref{S-tab:training}.

\subsection{Evaluation metrics and residual decomposition}
\label{sec:evaluation}

The residual is $r_{eik}=\ln Y_{eik}-\mu_{eik}$, where $\ln Y_{eik}$ is the observed logarithmic intensity measure at station $i$ and $\mu_{eik}$ is the corresponding predicted median. The root-mean-square error (RMSE) and mean residual are computed from $r$, whereas the NLL, continuous ranked probability score (CRPS) and 95\% interval coverage assess the predicted distribution. All five metrics are averaged first within earthquakes and then equally across earthquakes. For PGA, SA(0.2~s), SA(1~s) and SA(5~s), we also report the coefficient of determination $R^2$ with the same event-equal weighting. The 95\% confidence intervals of differences between models are obtained by a paired bootstrap over test earthquakes.

To analyze residual structure, we fit a crossed random-effects model \citep{alatik2010variability} separately for each intensity measure and training run. Let $r_{es}$ denote the residual of earthquake $e$ at station $s$:
\begin{equation}
 r_{es}=c+\delta B_e+\delta S2S_s+\delta WS_{es},
 \label{eq:reml}
\end{equation}
where the between-event term $\delta B_e$, site-to-site term $\delta S2S_s$ and remaining term $\delta WS_{es}$ are zero-mean normal with standard deviations $\tau$, $\sS$ and $\sR$, respectively, estimated by restricted maximum likelihood (REML). The total and within-event standard deviations are
\begin{equation}
 \sigma^2=\tau^2+\phi^2,\qquad
 \phi^2=\sS^{2}+\sR^{2}.
 \label{eq:variance}
\end{equation}
Here $\sigma$ means the total standard deviation, $\phi$ means the within-event standard deviations.
\FloatBarrier
\section{Results}\label{sec:results}

\subsection{Prediction performance}\label{sec:performance}

Across 450 earthquakes in the test dataset and 33 intensity measures, HGNN-GMM reduced event-equal log RMSE by 4.3\%, from 0.555 for the ANN to 0.531. The paired-event bootstrap 95\% confidence interval for the HGNN-minus-ANN difference of $-0.024$ was $[-0.029,-0.019]$, excluding zero. HGNN-GMM also achieved lower NLL and CRPS (Table~\ref{tab:performance}).

\begin{table}[!htbp]\centering\small
\caption{Predictive performance across 450 test earthquakes and 33 outputs. Metrics use equal event weighting and summarize three training runs; RMSE is calculated after averaging squared errors. Bias is observed minus predicted log intensity.}
\label{tab:performance}
\begin{tabular}{lrrrrr}\toprule
Model & RMSE & Bias & NLL & CRPS & Coverage (\%)\\\midrule
HGNN-GMM & 0.5311 & 0.0312 & 0.7423 & 0.2910 & 94.03\\
ANN-GMM & 0.5552 & 0.0199 & 0.7834 & 0.3042 & 95.06\\
\bottomrule\end{tabular}
\end{table}

The comparison with the Zhao models uses only the 36 test earthquakes and 742 records for which all four Zhao equations are applicable, with 26 common outputs (PGA and 25 SA periods through 5~s). The comparison of HGNN-GMM with the ANN in the preceding paragraph uses all 450 test earthquakes and 33 outputs. HGNN-GMM, the ANN and the Zhao models had RMSE values of 0.569, 0.604 and 1.008, respectively (Table~\ref{tab:common-main}). The mean residual of the Zhao models was $-0.43$, indicating systematic overprediction. For PGA, SA(0.2~s), SA(1~s) and SA(5~s) on the common subset, $R^2$ was high and similar for the two neural models, slightly higher for HGNN-GMM, and substantially lower for the Zhao models.

\begin{table}[!htbp]\centering\small
\caption{Predictive performance of the three models on the common subset of 36 earthquakes, 742 records and 26 outputs. Neural-model scores summarize three training runs with equal event weighting.}
\label{tab:common-main}
\begin{tabular}{lrrrr}\toprule
Model & RMSE & Bias & NLL & Coverage (\%)\\\midrule
HGNN-GMM & 0.5692 & 0.1878 & 0.8288 & 93.81\\
ANN-GMM & 0.6042 & 0.1844 & 0.8781 & 95.29\\
Zhao et al. (2016) & 1.0081 & -0.4322 & 1.5553 & 85.55\\
\bottomrule\end{tabular}
\end{table}

\begin{figure}[pos=htbp]\centering
\includegraphics[width=\linewidth,height=.75\textheight,keepaspectratio]{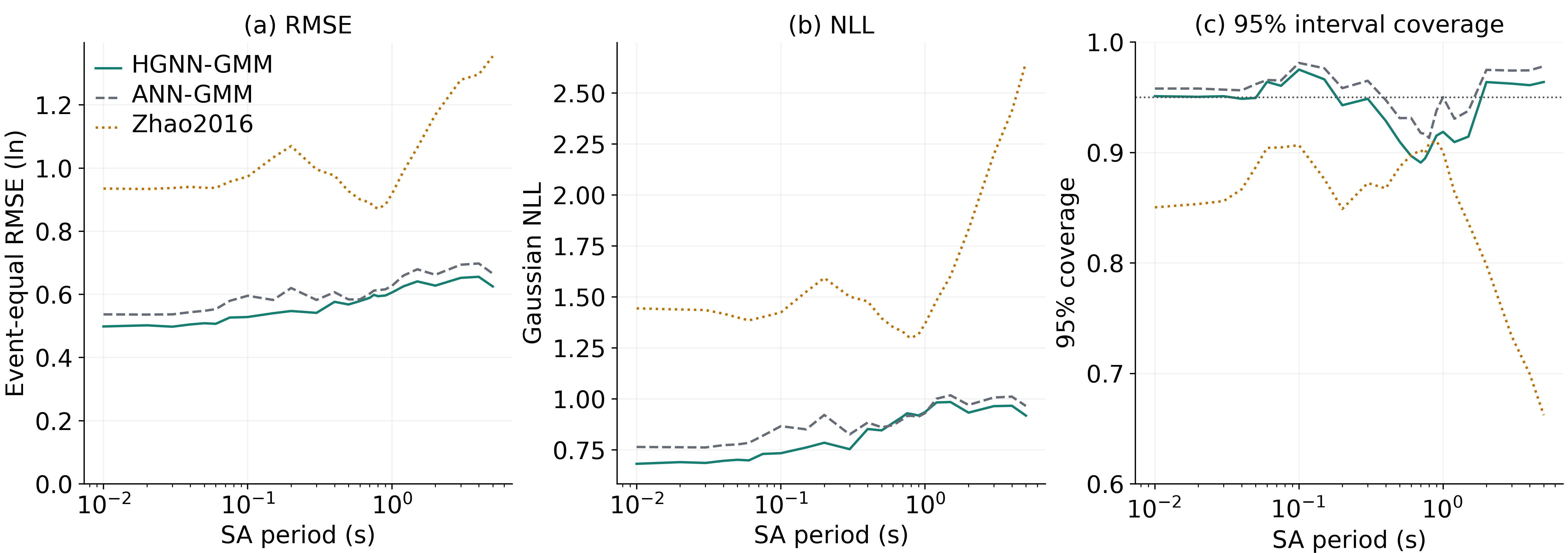}%
\caption{Period-dependent performance of HGNN-GMM, the ANN and the Zhao et al. (2016) models on the common subset (36 earthquakes, 742 records). (a) RMSE. (b) NLL. (c) 95\% interval coverage; the horizontal line marks the nominal level.}\label{fig:period-performance}\end{figure}

Figure~\ref{fig:period-performance} shows the common-subset comparison across SA periods through 5~s. HGNN-GMM had lower RMSE than the ANN at all periods. The largest improvement over the ANN occurred at SA(0.2~s), where RMSE decreased from 0.620 to 0.547 (\figref{fig:period-performance}a). NLL followed the same pattern (\figref{fig:period-performance}b): HGNN-GMM had lower NLL than the ANN at short periods, the two neural models were similar between about 0.4 and 1~s, and HGNN-GMM was again slightly lower at longer periods. The NLL of the Zhao models was between 1.3 and 1.6 up to 1~s and increased to about 2.6 at 5~s, consistent with their larger RMSE. The 95\% interval coverage of both neural models was between 0.89 and 0.98 (\figref{fig:period-performance}c). HGNN-GMM stayed close to the nominal level below 0.05~s, whereas the ANN was slightly above it, and both models fell below the nominal level between about 0.5 and 1.5~s. The coverage of the Zhao models remained below the nominal level at all periods and decreased from about 0.9 at 1~s to 0.67 at 5~s.

\subsection{Residual components and station-to-station differences}\label{sec:residuals}

\begin{figure}[pos=htbp]\centering
\includegraphics[width=\linewidth,height=.75\textheight,keepaspectratio]{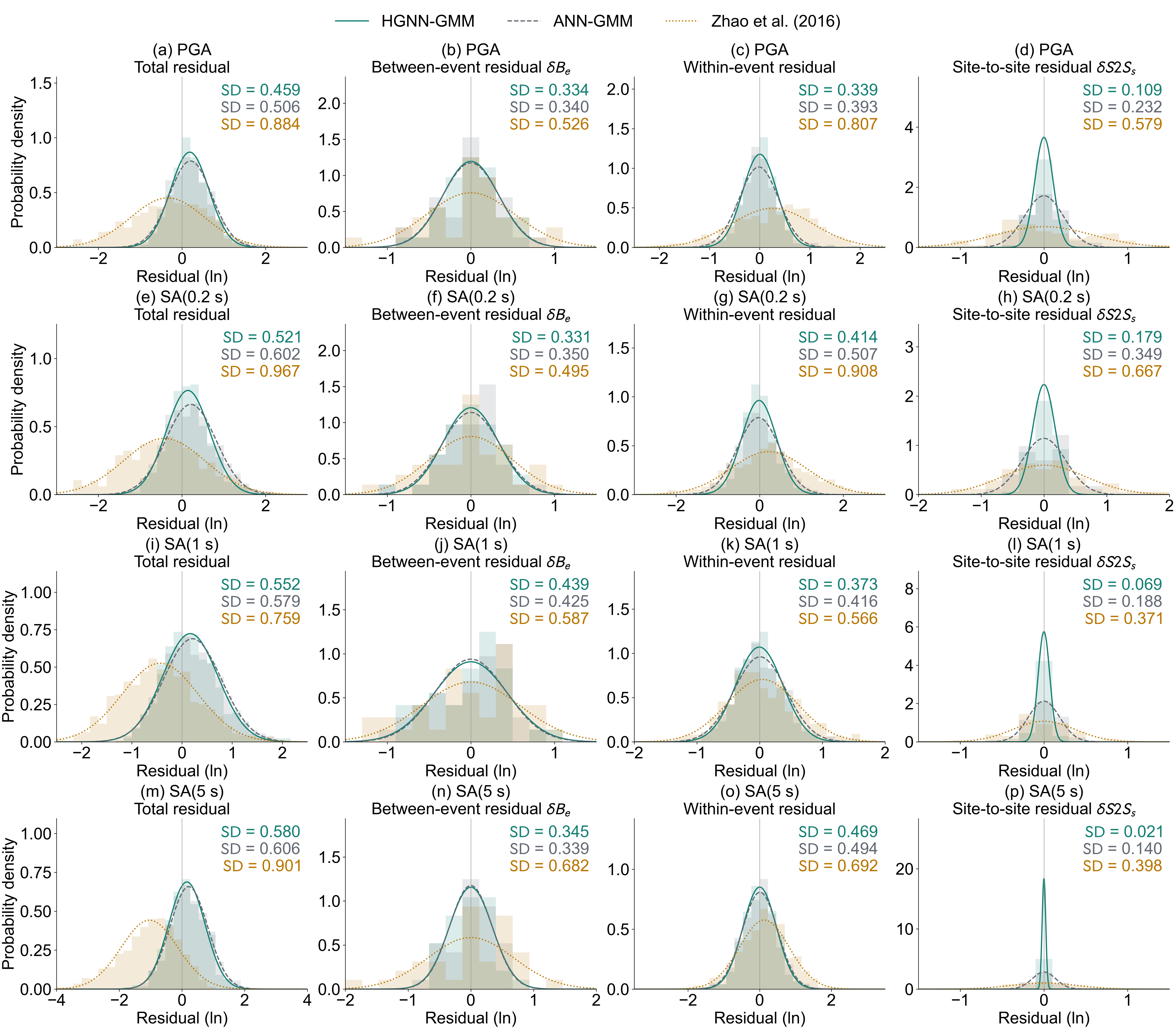}%
\caption{Residual distributions of HGNN-GMM, the ANN and the Zhao et al. (2016) models on the common subset. Rows show PGA, SA(0.2~s), SA(1~s) and SA(5~s). Columns show total residuals (742 records), between-event residuals $\delta B_e$ (36 earthquakes), within-event residuals (742 records) and site-to-site residuals $\delta S2S_s$ (65 stations). Shaded histograms show the empirical distributions, and curves show normal densities fitted with the sample mean and sample standard deviation ($n-1$ denominator). SD values are sample standard deviations of the plotted residuals. Between-event and site-to-site residuals are fitted random effects, which are shrunk toward zero. Neural network models are based on fixed seed of 42.}\label{fig:residuals}\end{figure}

Figure~\ref{fig:residuals} compares the residual distributions of HGNN-GMM, the ANN and the Zhao models for PGA, SA(0.2~s), SA(1~s) and SA(5~s) on the common subset of 36 earthquakes, 742 records and 65 stations, using seed~42 for the neural models. The columns show total, between-event, within-event and site-to-site residuals. Mean total residuals were $+0.14$ to $+0.19$ for HGNN-GMM, indicating slight underprediction, and $-0.34$ to $-1.04$ for the Zhao models, indicating systematic overprediction. Between-event and site-to-site residuals were centered near zero for all three models. The decomposition locates the difference between the models in the site term. In the between-event column, the between-event term is of comparable magnitude to the within-event term for both neural models, so it is a major contributor to their total dispersion. HGNN-GMM and the ANN are, however, nearly indistinguishable here, with SD of 0.334 and 0.340 for PGA, a maximum difference of 0.015 across the four intensity measures, and at SA(1~s) the HGNN-GMM value of 0.439 slightly exceeds the ANN value of 0.425. The Zhao residuals are markedly wider in the same column, with SD from 0.495 at SA(0.2~s) to 0.682 at SA(5~s), between 1.4 and 2.0 times the neural-model values, indicating a larger event-to-event misfit.

The site-to-site column carries the largest contrast. For the Zhao models the site-to-site SD is 0.579, 0.667, 0.371 and 0.398 for PGA, SA(0.2~s), SA(1~s) and SA(5~s), and the corresponding density is broad and nearly flat, so that most of the station-to-station variability remains in the residuals. For HGNN-GMM the same quantities are 0.109, 0.179, 0.069 and 0.021, against 0.232, 0.349, 0.188 and 0.140 for the ANN. Relative to the ANN, HGNN-GMM reduces the site-to-site SD by 53\%, 49\%, 63\% and 85\%, and the reduction is largest at the longest period. The within-event column shows the same ordering, with SD of 0.339 to 0.469 for HGNN-GMM against 0.393 to 0.507 for the ANN.

The improvement is therefore concentrated in the site-to-site term. Both HGNN and ANN models predict event-wide amplitudes equally well. HGNN-GMM resolves station-to-station differences that the ANN and the empirical model leave in the residuals. Residual trends against magnitude, rupture distance and $\Vs$ are shown in Supplementary Figure~\ref{S-fig:trends}.

\begin{figure}[pos=htbp]\centering
\includegraphics[width=\linewidth,height=.75\textheight,keepaspectratio]{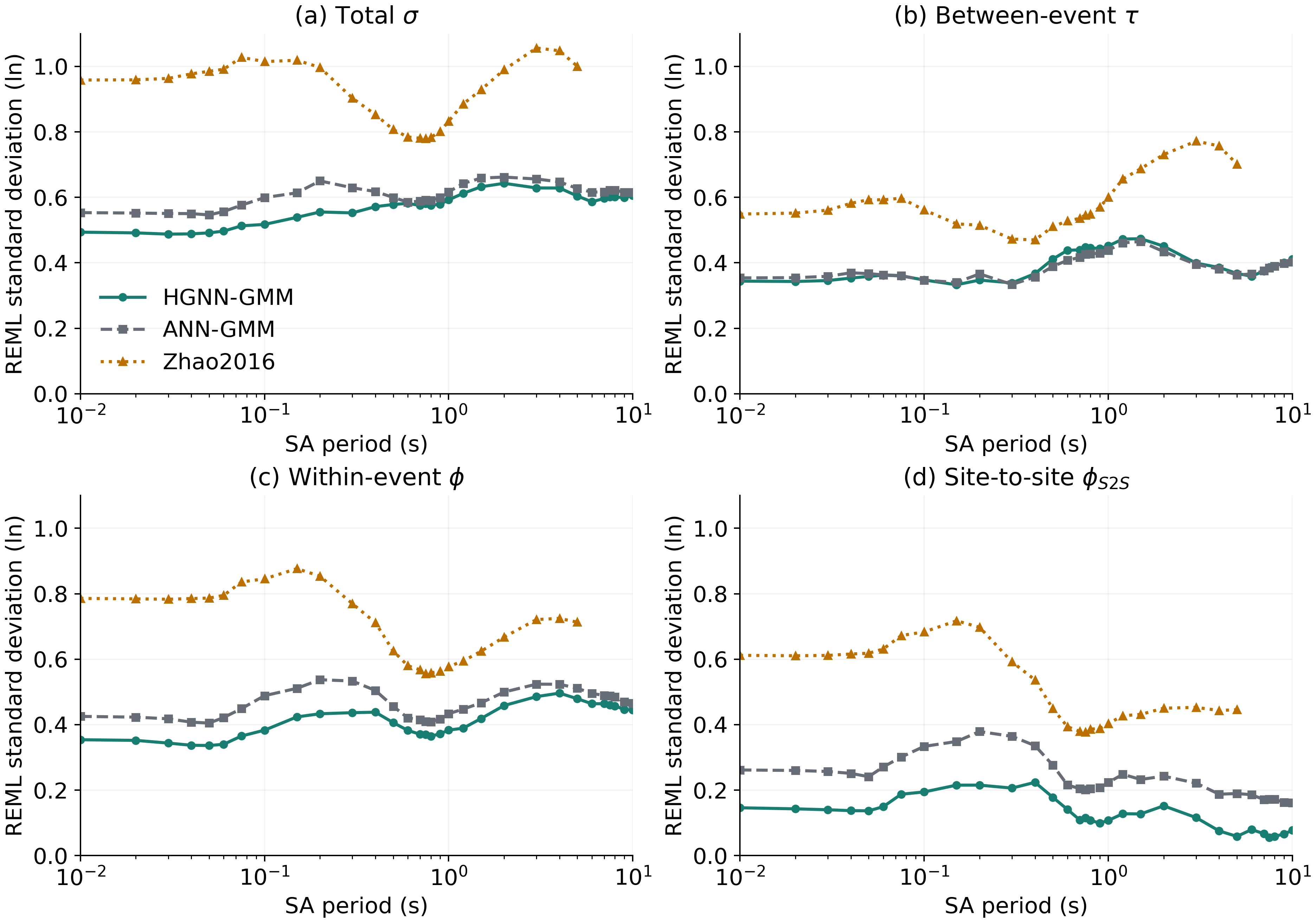}%
\caption{REML standard deviations of the residual components of HGNN-GMM, the ANN and the Zhao et al. (2016) models on the common subset. Neural-model results use seed~42. (a) Total $\sigma$. (b) Between-event $\tau$. (c) Within-event $\phi$. (d) Site-to-site $\sS$. Neural-model curves extend to 10~s and Zhao curves to 5~s.}\label{fig:reml}\end{figure}

Figure~\ref{fig:reml} shows the standard deviations of the residual components across periods on the same subset. HGNN-GMM had the lowest total and within-event standard deviations at all periods. Its between-event standard deviation $\tau$ was similar to that of the ANN (Figure~\ref{fig:reml}b), so the reduction in $\sigma$ came from the within-event part (Figure~\ref{fig:reml}c). The largest difference was in the site-to-site component: $\sS$ ranged from 0.06 to 0.22 for HGNN-GMM, 0.16 to 0.38 for the ANN and 0.38 to 0.72 for the Zhao models (Figure~\ref{fig:reml}d). The residual decomposition on the full test set showed the same pattern (Supplementary Table~\ref{S-tab:pga}). For PGA, $\sigma$ decreased from 0.583 for the ANN to 0.532 for HGNN-GMM, $\phi$ from 0.481 to 0.414 and $\sS$ from 0.240 to 0.117, whereas $\tau$ remained at 0.330 and 0.333. Less systematic station-to-station variability remained in the HGNN-GMM residuals, indicating that HGNN-GMM captured more of the differences in site response among stations.

Then we examined these station-to-station differences by comparing stations with contrasting depths to the Japan Integrated Velocity Structure Model (JIVSM) $V_S=3.2$~km/s layer, using OpenAmp's \texttt{JIVSM\_D14} field (Table~5 of \citealp{zhu2026openamp}). Shallow and deep groups used the lower and upper depth quartiles across all 83 stations (150~m and 1,511~m). Within each test earthquake, eligible deep--shallow pairs had rupture-distance differences $\leq10$~km and source-azimuth differences $\leq15^{\circ}$. Station separation was limited to 50~km and the larger-to-smaller $\Vs$ ratio to 1.5. These constraints make the two stations of a pair share the source, path and near-surface terms. Matching rupture distance and source azimuth removes differences in geometric spreading, anelastic attenuation and radiation pattern, and the separation limit keeps the pair within one regional geological setting. The $\Vs$ ratio then keeps shallow-site amplification comparable, so that the depth to the basin layer is the dominant remaining difference between the pair.

For station pair $q$ in earthquake $e$, the log contrast at period $T$ is $\Delta_{eq}(T)=\ln[SA_{e,D}(T)/SA_{e,S}(T)]$, where $D$ and $S$ denote the deep and shallow stations, respectively. The geometric mean deep-to-shallow SA ratio averages $\Delta_{eq}$ across eligible earthquakes within each pair and then equally across pairs before exponentiation. The model curves also average across the three training runs. The contrast RMSE averages squared errors across training runs and eligible pairs within each earthquake, then equally across earthquakes before taking the square root.

\begin{figure}[pos=htbp]\centering
\includegraphics[width=\linewidth,height=.75\textheight,keepaspectratio]{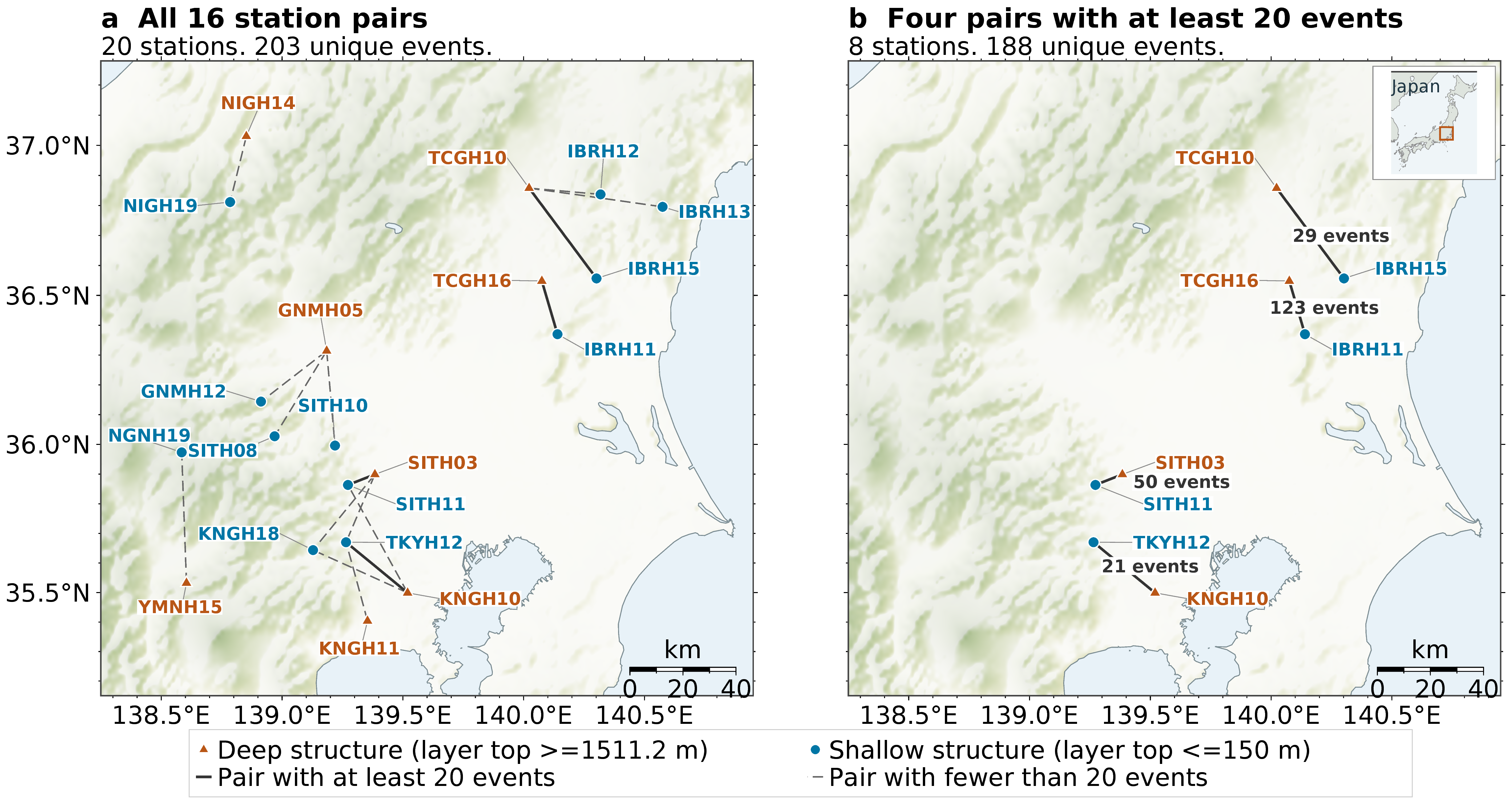}%
\caption{Distribution of deep--shallow station pairs. The full set comprises 16 pairs involving 20 stations (a). The higher-support subset comprises four pairs involving eight stations, each with at least 20 earthquakes (b).}\label{fig:pairs}\end{figure}

The full comparison comprised 16 pairs involving 20 stations and 203 earthquakes (\figref{fig:pairs}a). The higher-support subset comprised four pairs involving eight stations and 188 earthquakes, with at least 20 eligible earthquakes per pair (\figref{fig:pairs}b).

\begin{figure}[pos=htbp]\centering
\includegraphics[width=\linewidth,height=.75\textheight,keepaspectratio]{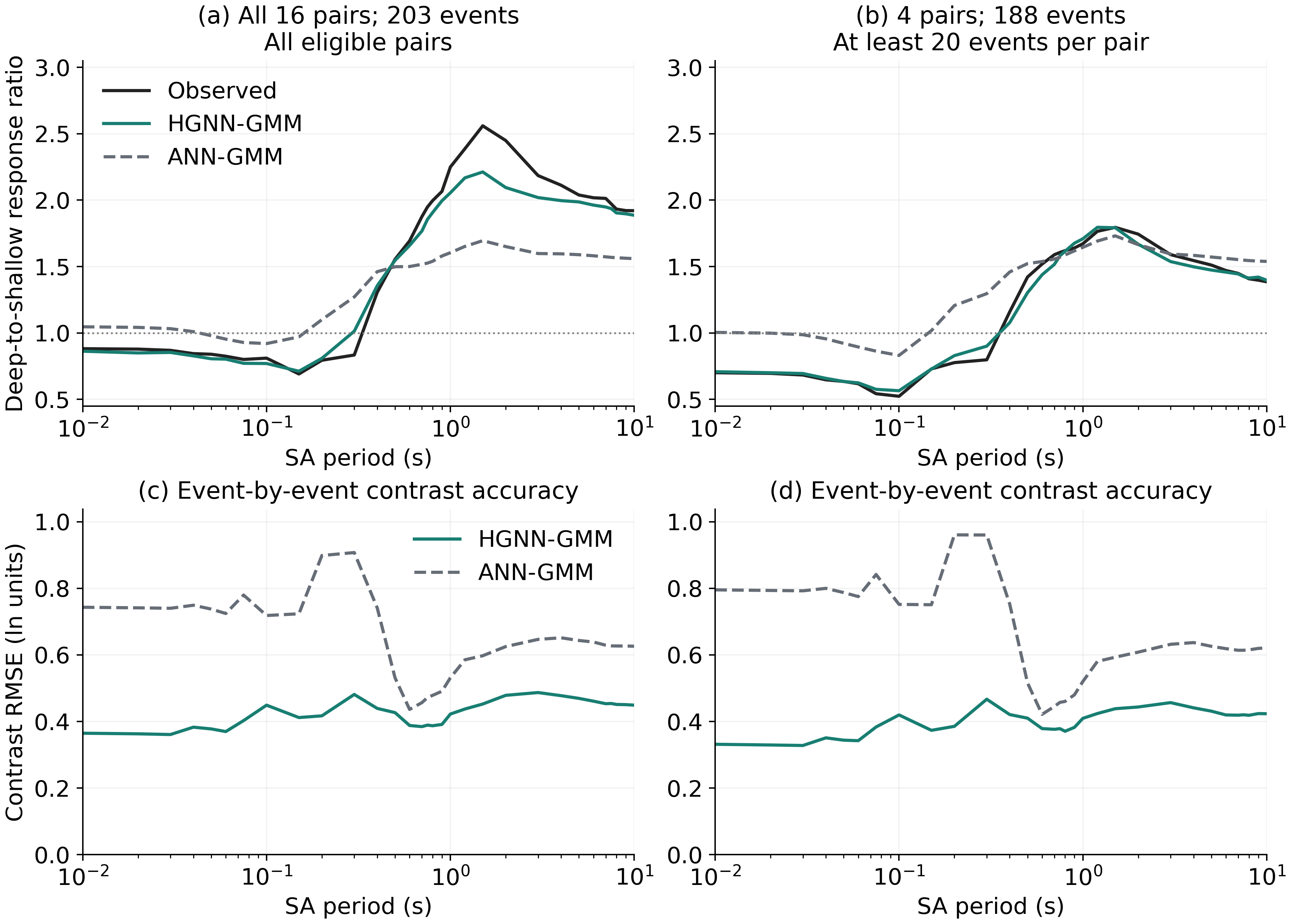}%
\caption{Deep--shallow station responses. Top: geometric mean deep-to-shallow SA ratios, with equal pair weighting. Bottom: eventwise log-contrast RMSE, with equal earthquake weighting. Left: all 16 pairs and 203 earthquakes. Right: four higher-support pairs and 188 earthquakes.}\label{fig:depth}\end{figure}

Across all 16 pairs, the observed deep-to-shallow response ratio was below one at short periods and above one at intermediate and long periods (\figref{fig:depth}a). HGNN-GMM followed the observed ratio below 0.3~s, whereas the ANN ratio remained close to one. At 2~s, the observed ratio was 2.45, compared with 2.09 for HGNN-GMM and 1.65 for the ANN. HGNN-GMM more closely reproduced this contrast, consistent with greater long-period amplification at stations over deeper sediments. In the higher-support subset, the two models gave similar ratios at 2~s (1.67 for HGNN-GMM and 1.66 for the ANN, compared with 1.74 observed). At short periods, HGNN-GMM reproduced the observed deamplification, with ratios of 0.57 and 0.52 at 0.1~s for HGNN-GMM and the observations, respectively, whereas the ANN gave 0.83 at 0.1~s and exceeded one from 0.15 to 0.3~s (\figref{fig:depth}b).

HGNN-GMM achieved lower eventwise contrast errors than the ANN across the evaluated period range, indicating more accurate station contrasts for individual earthquakes, even at periods where the mean ratios of the two models were similar. At 2~s, contrast RMSE was 0.48 for HGNN-GMM and 0.63 for the ANN across all pairs (\figref{fig:depth}c), and 0.44 and 0.61 in the higher-support subset (\figref{fig:depth}d).

Neither model used deep-structure parameters as inputs, and the ANN received the same station coordinates and $\Vs$. The better reproduction of these period-dependent contrasts by HGNN-GMM therefore indicates that, at stations with recordings in the training set, neighborhood information helped the model learn response differences associated with regional deep sedimentary structure. Predictions at stations without such recordings are examined in Section~\ref{sec:holdout}.

An error identity provided a complementary view of the improvement, independent of the random-effects assumptions. For each earthquake and intensity measure, mean squared error equals the squared event-mean residual plus the mean squared event-centered residual,
\begin{equation}
 \overline{r_e^2}=\bar r_e^{\,2}+\overline{(r_e-\bar r_e)^2}.
 \label{eq:identity}
\end{equation}
Across all outputs, event-centered RMSE was 0.404 for HGNN-GMM and 0.438 for the ANN, a reduction of 7.7\%. The corresponding RMS event-mean residuals were similar, at 0.344 and 0.341. At SA(0.2~s), event-centered RMSE decreased from 0.500 to 0.429 (Supplementary Figure~\ref{S-fig:identity}). HGNN-GMM therefore improved predictions of relative ground-motion differences among stations within an earthquake, while the models had comparable accuracy for event-wide amplitudes.

\subsection{Case study}

\begin{figure}[pos=htbp]\centering
\includegraphics[width=\linewidth,height=.75\textheight,keepaspectratio]{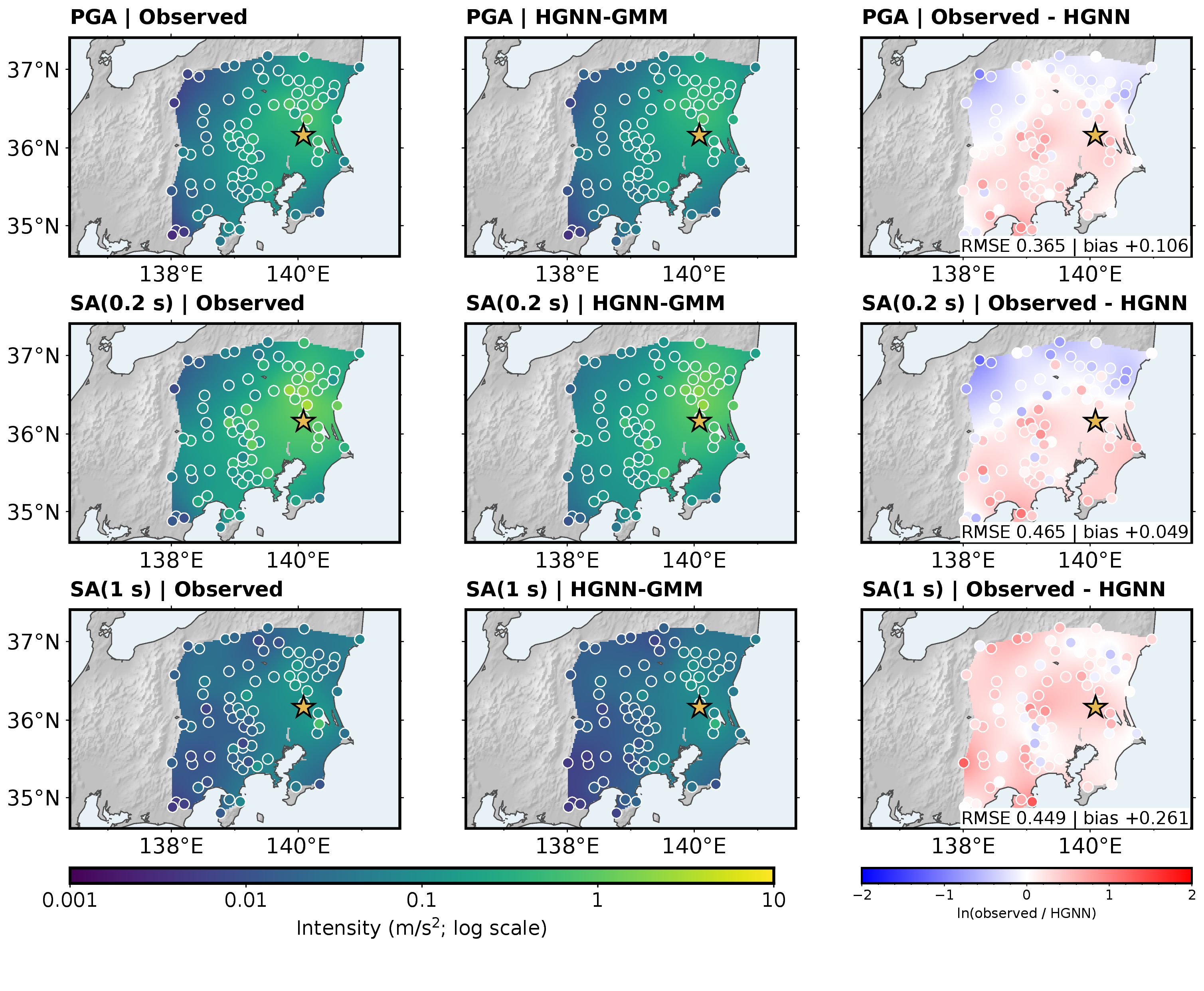}%
\caption{Spatial predictions for the intraslab test earthquake 20110715210100 ($\Mw=5.5$, depth 66~km, 75 records). Columns show observations, HGNN-GMM medians and observed-minus-predicted log residuals; rows show PGA, SA(0.2~s) and SA(1~s). Circles show station values, and gold stars mark the epicenter. Red residuals indicate observations above predictions and blue residuals the reverse.}\label{fig:spatial}\end{figure}

The test earthquake with the most station records, 20110715210100 ($\Mw=5.5$, depth 66~km, 75 records), illustrates HGNN-GMM's spatial predictions (\figref{fig:spatial}). Columns show observations, predicted medians and observed-minus-predicted log residuals. Rows show PGA, SA(0.2~s) and SA(1~s). Spatial maps were obtained by ordinary kriging of the log intensities with an exponential covariance and a nugget, whose parameters were estimated by maximum likelihood from the observed station values for each earthquake and intensity measure. The same kriging weights were applied to the observed and predicted values, so the residual map equals the difference between the two maps.

\figref{fig:spatial} shows that HGNN-GMM reproduced the broad spatial pattern, with stronger ground motion toward the south and south-east, closest to the epicenter, and decreasing intensities north-westward. Event-mean residuals were 0.11, 0.05 and 0.26 for PGA, SA(0.2~s) and SA(1~s), respectively. Supplementary Figures~\ref{S-fig:case-interface} and \ref{S-fig:case-largest} show the interface test earthquake 20090201065200 ($\Mw=5.7$, 67 records) and the largest test earthquake 20070325094200 ($\Mw=6.7$, 50 records).

\FloatBarrier
\section{Discussion}\label{sec:discussion}

\subsection{Roles of source--site separation and neighborhood information}

The comparison between HGNN-GMM and the ANN combines two differences: neighborhood information and the representation scheme. To isolate the role of source--site separation, we built a homogeneous graph model as a control. It uses stations as the only node type and receives exactly the same information as HGNN-GMM, namely the source, site and path attributes and the five neighbors, but does not encode source and site attributes separately. Instead, the two are concatenated and mapped by a single encoder to a 256-dimensional state, which is split into two 128-dimensional parts. One part produces the attention queries, keys and values. The other conditions the edge biases and enters the decoder. In the homogeneous model, source and site information are therefore mixed at the encoding stage, and every station representation depends jointly on the earthquake and the station. The attention layer, decoder and neighborhood graph are identical in both models, and their parameter counts are 151,302 and 152,326, a difference of 0.7\%.

Both models were retrained with the same training settings and the same three random seeds; seed-to-seed scatter is reported in Supplementary Section~\ref{S-sec:S-training}. On the full test set, HGNN-GMM achieved an RMSE of 0.530, compared with 0.541 for the homogeneous model, a reduction of 2.1\%. The paired-event bootstrap 95\% confidence interval for the difference of $-0.011$ was $[-0.016,-0.007]$, excluding zero. The corresponding NLL values were 0.748 and 0.778 (Supplementary Figure~\ref{S-fig:homo-performance}).

\begin{figure}[pos=htbp]\centering
\includegraphics[width=\linewidth,height=.75\textheight,keepaspectratio]{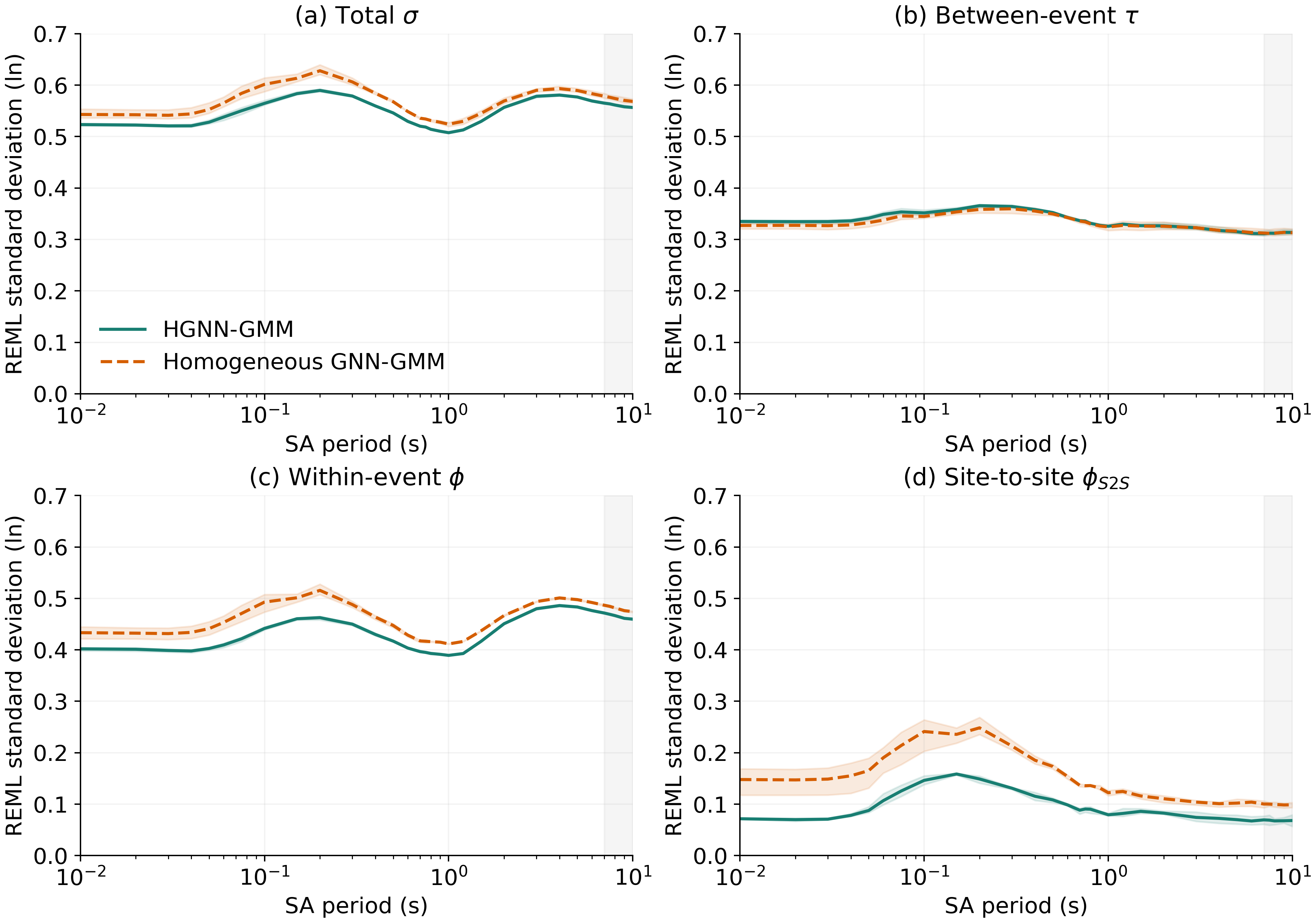}%
\caption{Residual standard deviations of HGNN-GMM and the homogeneous graph model: (a) total $\sigma$, (b) between-event $\tau$, (c) within-event $\phi$ and (d) site-to-site $\sS$. Curves show the square root of the variance averaged over three training runs, and shading shows the range across runs.}\label{fig:homogeneous}\end{figure}

The residual decomposition shows that the two representations differ mainly in the site-to-site component (\figref{fig:homogeneous}). HGNN-GMM had a lower $\sS$ for all 33 outputs, with the homogeneous model's values 1.3--2.1 times larger: 0.072 versus 0.148 at PGA and 0.149 versus 0.248 at SA(0.2~s). The within-event standard deviation $\phi$ and total standard deviation $\sigma$ were also lower for all outputs, whereas the between-event standard deviation $\tau$ was similar. This pattern matches the comparison between HGNN-GMM and the ANN. With identical input information, representing event-shared source information separately from station-specific information therefore enables the model to capture repeatable response differences among stations more effectively.

\begin{figure}[pos=htbp]\centering\includegraphics[width=.6\linewidth]{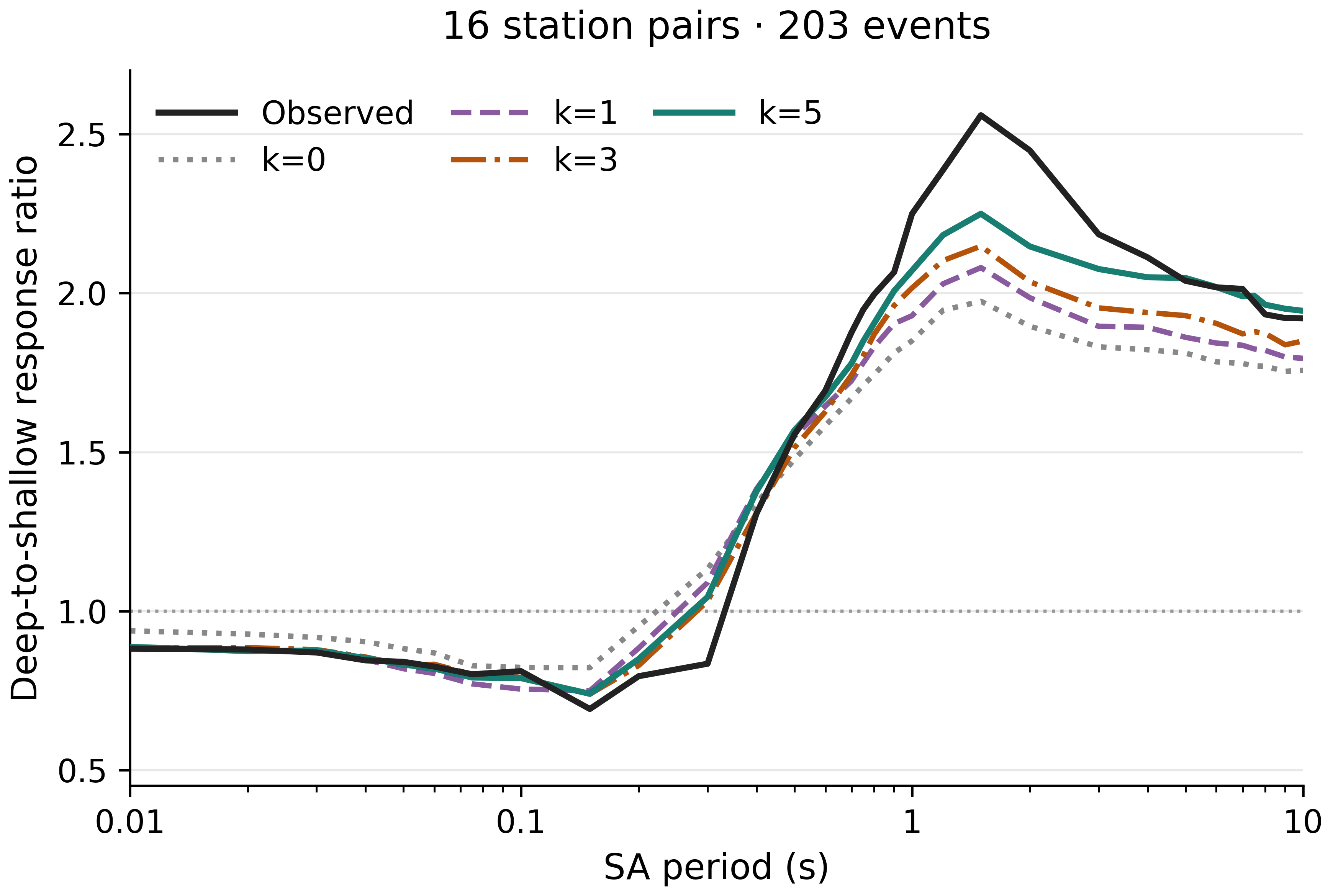}\caption{Geometric mean deep-to-shallow SA ratios for all 16 deep--shallow station pairs and 203 earthquakes, observed and predicted by HGNN-GMM with the $k=0$, 1, 3 and 5 nearest neighboring stations. Ratios use equal pair weighting, and predictions are averaged over three training runs.}\label{fig:neighbors}\end{figure}

To examine the role of neighborhood information, we retrained HGNN-GMM with the $k=0$, 1, 3 and 5 nearest stations, where $k=0$ removes the neighborhood summary. Introducing neighbors clearly reduced $\sS$, whereas $\tau$ remained essentially unchanged, consistent with the comparisons above. At deep--shallow station pairs, the predicted long-period deep-to-shallow response ratio approached the observed ratio as the number of neighbors increased (\figref{fig:neighbors}). At 2~s, for example, the predicted ratio increased from 1.90 for $k=0$ to 1.99, 2.04 and 2.15 for $k=1$, 3 and 5, compared with 2.45 observed. Adding neighboring stations therefore helps the model reproduce the average relative amplification at long periods more accurately.

\subsection{Sources of improvement and nonergodic interpretation}

These comparisons lead to the same conclusion: the improvement of HGNN-GMM is concentrated in the site-to-site and within-event components, while the between-event component is essentially unchanged. This is consistent with the information available to the model. HGNN-GMM and the ANN share the same source inputs and therefore predict the average amplitude of an earthquake equally well; $\tau$ mainly reflects source differences, such as variations in stress drop, that are not explained by magnitude, depth and mechanism. What HGNN-GMM additionally receives are the attributes of neighboring stations and their geometric relationships to the target station and the source. This information mainly describes relative differences among stations during the same earthquake and therefore reduces $\sS$ and the within-event error.

From the perspective of nonergodic ground-motion modeling, a lower $\sS$ means that the model absorbs repeatable station effects that would otherwise be treated as aleatory variability \citep{alatik2010variability,lavrentiadis2023overview}. Conventional nonergodic models usually represent such effects through spatially varying coefficients or station-specific terms \citep{landwehr2016nonergodic,sung2024japan}, whereas HGNN-GMM learns them directly from station attributes and neighborhood information. The lower $\sS$ of HGNN-GMM relative to the ANN, which received the same $\Vs$ and coordinates, indicates that neighborhood information supplements the local response that these attributes alone cannot describe.

The deep--shallow comparison in Section~\ref{sec:residuals} points to a physical origin for part of these repeatable effects. At stations over deep sediments, HGNN-GMM reproduced deamplification at short periods and amplification at intermediate and long periods, consistent with the amplification of long-period ground motion by the deep sedimentary layers of the Kanto basin \citep{sung2025simulation}. Neither model received any measure of sediment thickness: the depth to the JIVSM $V_S=3.2$~km/s layer was used only to define the shallow and deep groups, and the inputs were $\Vs$, coordinates, source parameters and neighboring-station attributes. The deep--shallow contrast is therefore recovered without any explicit description of basin depth. Neighborhood aggregation assumes that site properties vary continuously between neighboring stations, and the agreement between the predicted contrast and the expected deep-basin response shows that this assumption is consistent with the spatial variation of basin depth itself, and not only with the attributes supplied to the model. HGNN-GMM therefore has the potential to predict the variation of basin depth, and explorations in this direction are worthwhile.

\subsection{Prediction at unrecorded stations}
\label{sec:holdout}

The deep--shallow comparison in Section~\ref{sec:residuals} evaluates predictions for new earthquakes at stations with recordings in the training set. To test whether HGNN-GMM can predict stations without such recordings, we selected three of the higher-support pairs in \figref{fig:pairs} in descending order of matched earthquakes, TCGH16--IBRH11, SITH03--SITH11 and TCGH10--IBRH15, and conducted a separate holdout experiment for each. In each experiment, all records of the two stations were excluded from training and validation, and the two stations were removed as neighbors of other stations; at test time, they received neighborhood information only from the remaining 81 stations. The earthquake partition and training settings were unchanged, and each model was retrained with three random seeds. The three experiments were independent: only the current pair was withheld, and previously withheld stations were returned to training.

Table~\ref{tab:holdout} compares the station-pair contrast RMSE over the 33 outputs on the same matched earthquakes when the two stations were included in training and when they were withheld. After withholding, the errors of HGNN-GMM increased markedly for all three pairs, from 0.40 to 0.69 for TCGH16--IBRH11, from 0.43 to 1.45 for SITH03--SITH11 and from 0.35 to 0.59 for TCGH10--IBRH15. Its advantage over the ANN also disappeared: the two models performed similarly for the first pair (0.69 for both), and the ANN had smaller errors for the other two pairs (1.36 and 0.52). The deep-to-shallow response ratios and contrast errors of the withheld pairs are shown in Supplementary Figure~\ref{S-fig:holdout}.

These results indicate that the improvement of HGNN-GMM in $\sS$ derives mainly from repeatable site effects learned from the recordings of the target stations; the static attributes of neighboring stations alone are not sufficient to recover the local spectral shape of a station reliably. This is consistent with a general property of nonergodic models: station terms are constrained by observations at the station, and at unrecorded locations predictions revert toward the regional average \citep{lavrentiadis2023overview}. HGNN-GMM is therefore best suited to predicting new earthquakes at existing stations, for example for scenario ground-motion prediction and seismic hazard analysis within the network. Predictions at unrecorded locations will require additional inputs that directly reflect local response, such as the site fundamental frequency $f_0$, deep-structure parameters or constraints from simulations.

\begin{table}[!htbp]\centering\small
\caption{Station-pair contrast RMSE (33 outputs, natural-log units) for the three withheld station pairs. ``Included'' denotes the 83-station models of Section~\ref{sec:results}; ``withheld'' denotes models trained without the two stations. Both use the same matched earthquakes.}
\label{tab:holdout}
\begin{tabular}{lrrrrr}\toprule
 & & \multicolumn{2}{c}{HGNN-GMM} & \multicolumn{2}{c}{ANN}\\\cmidrule(lr){3-4}\cmidrule(lr){5-6}
Station pair (deep/shallow) & Earthquakes & Included & Withheld & Included & Withheld\\\midrule
TCGH16/IBRH11 & 123 & 0.40 & 0.69 & 0.50 & 0.69\\
SITH03/SITH11 & 50 & 0.43 & 1.45 & 1.17 & 1.36\\
TCGH10/IBRH15 & 29 & 0.35 & 0.59 & 0.35 & 0.52\\\bottomrule
\end{tabular}
\end{table}

\subsection{Relation to ergodic empirical models}

The Zhao et al. (2016) models are widely used ground-motion models for Japan. On the common subset, their RMSE was 1.01 and their mean residual $-0.43$ (Section~\ref{sec:performance}). This gap reflects differences in model scope and input conditions rather than the quality of the models. The Zhao models are ergodic models developed from Japan-wide data and are intended for a broad range of sites and earthquakes across the country. They are not calibrated to the path and site effects of the Kanto region. The two neural models, in contrast, were trained on recordings from the same 83 stations at which they were tested. In addition, the conditions of application here differ from the original formulation of the Zhao models: site classes were derived from $\Vs$ rather than from site periods, the volcanic path distance was set to zero, and the intensity measures were RotD50 rather than the geometric mean of the two horizontal components (Supplementary Section~\ref{S-sec:S-zhao}). The comparison therefore shows the improvement achievable with models trained on regional data, which motivates regional nonergodic models, rather than an evaluation of the Zhao models themselves.

\subsection{Relation to simulation-based graph models}

\citet{arzabala2026nonergodic} developed a nonergodic GNN from CyberShake simulations that captures the spatial distribution of long-period ground motion between 2 and 10~s in southern California and was tested against the 2019 Ridgecrest earthquake. Simulations provide broad spatial coverage, abundant large-earthquake scenarios and the possibility of including predictors such as basin depth explicitly. The present study is complementary in three respects. First, it is based on recorded ground motions and covers PGA, PGV and SA from 0.01 to 10~s, including short periods that are difficult to simulate reliably. Second, it predicts the probability distribution of ground motion directly rather than residuals relative to an ergodic model. Third, it represents sources and stations separately in a heterogeneous graph and uses residual decomposition to locate the improvement. The two approaches can be combined, for example by pretraining on simulations and fine-tuning on recordings, or by adding basin depth and similar parameters as station-node attributes.

\subsection{Limitations and outlook}

This study focused on predictions for new earthquakes at existing stations, and the holdout experiments in Section~\ref{sec:holdout} show that the current model transfers only partially to unrecorded stations; more systematic spatial validation, such as leave-station-out or spatially blocked cross-validation, is needed. The model currently provides marginal distributions for each station and period and does not describe correlations among stations or periods; applications to regional seismic hazard analysis or scenario ground-motion fields will require combining it with a spatial correlation model. Extending the approach to other regions, adding further station attributes such as $f_0$, $Z_{1.0}$ or deep-structure parameters, and combining recordings with simulations are promising directions for future work.
\FloatBarrier
\section{Conclusions}

We proposed HGNN-GMM, a heterogeneous graph neural network for regional ground-motion prediction that represents earthquake sources and stations as separate node types, carries path attributes on source--site edges and passes spatial information through interstation neighborhood edges. Trained on 54,619 records from 2,171 earthquakes at 83 KiK-net stations in the Kanto region, Japan, the model predicts PGA, PGV and SA from 0.01 to 10~s. HGNN-GMM achieved the best performance of all models compared. Across 450 test earthquakes, it reduced log RMSE by 4.3\% relative to an ANN with the same inputs, from 0.555 to 0.531, with lower NLL and CRPS; on the common subset, its RMSE of 0.569 compared with 0.604 for the ANN and 1.008 for the Zhao et al. (2016) models. The gain came from a better description of station response: the site-to-site standard deviation $\sS$ for PGA was more than halved, from 0.240 to 0.117, while the between-event standard deviation $\tau$ was unchanged. HGNN-GMM thus resolves differences among stations during an earthquake that a pointwise model treats as aleatory variability. Spatial predictions for representative earthquakes reproduced the observed distribution of ground motion across the network. The model also captured site effects of deep sedimentary structure without any deep-structure input: at deep--shallow station pairs, it reproduced the short-period deamplification and the intermediate- and long-period amplification at stations over deep sediments, reducing the contrast RMSE at 2~s from 0.63 for the ANN to 0.48. This capability is learned from recordings at the target stations and does not carry over to stations withheld from training. With identical inputs, HGNN-GMM also outperformed a homogeneous graph model, reducing RMSE by 2.1\% and $\sS$ at all 33 outputs, which establishes the separation of source and station representations as a key element of the architecture. HGNN-GMM is therefore an effective model for predicting ground motion from new earthquakes at existing stations, and graph neural networks trained on recordings offer a direct route to regional nonergodic ground-motion modeling.
\section*{Data and resources}

The ground-motion data used in this study were taken from the harmonized KiK-net and K-NET flatfile of \citet{loviknes2026flatfile}, available at \url{https://doi.org/10.5880/GFZ.LKUT.2026.003}. Station information was taken from the site database of \citet{zhu2021site} and the OpenAmp database \citep{zhu2026openamp}. The Zhao et al. (2016) models were computed with the OpenQuake engine \citep{pagani2014openquake}. The codes used in this paper will be publicly available on GitHub at \url{https://github.com/XianweiLiu-China/HGNN-GMM.git}.

\section*{Acknowledgements}

This work is supported by the National Natural Science Foundation of China (Grant Number 52608835, 52378541) and the Jiangxi Provincial Training Program for Early-Career Young Science and Technology Talents (Grant Number 20262BEJ730324-1). We thank Karina Loviknes and her coauthors for compiling the harmonized KiK-net and K-NET flatfile on which this study is based \citep{loviknes2026flatfile}.

\section*{Declaration of Generative AI and AI-assisted technologies in the writing process}

During the preparation of this work, the authors used generative artificial intelligence tools to convert the manuscript into the journal's LaTeX template and to improve the readability and language of the text. After using these tools, the authors reviewed and edited the content as needed and take full responsibility for the content of the published article.

\section*{Declaration of competing interest}

The authors declare that they have no known competing financial interests or personal relationships that could have appeared to influence the work reported in this paper.
\FloatBarrier

\bibliographystyle{cas-model2-names}
\bibliography{references}

\begin{thebibliography}{33}
\expandafter\ifx\csname natexlab\endcsname\relax\def\natexlab#1{#1}\fi
\providecommand{\url}[1]{\texttt{#1}}
\providecommand{\href}[2]{#2}
\providecommand{\path}[1]{#1}
\providecommand{\DOIprefix}{doi:}
\providecommand{\ArXivprefix}{arXiv:}
\providecommand{\URLprefix}{URL: }
\providecommand{\Pubmedprefix}{pmid:}
\providecommand{\doi}[1]{\href{http://dx.doi.org/#1}{\path{#1}}}
\providecommand{\Pubmed}[1]{\href{pmid:#1}{\path{#1}}}
\providecommand{\bibinfo}[2]{#2}
\ifx\xfnm\relax \def\xfnm[#1]{\unskip,\space#1}\fi
\bibitem[{Abrahamson et~al.(2019)Abrahamson, Kuehn, Walling and
  Landwehr}]{abrahamson2019hazard}
\bibinfo{author}{Abrahamson, N.}, \bibinfo{author}{Kuehn, N.},
  \bibinfo{author}{Walling, M.}, \bibinfo{author}{Landwehr, N.},
  \bibinfo{year}{2019}.
\newblock \bibinfo{title}{Probabilistic {Seismic} {Hazard} {Analysis} in
  {California} {Using} {Nonergodic} {Ground} {Motion} {Models}}.
\newblock \bibinfo{journal}{Bulletin of the Seismological Society of America}
  \bibinfo{volume}{109}, \bibinfo{pages}{1235--1249}.
\newblock \DOIprefix\doi{10.1785/0120190030}.
\bibitem[{Al~Atik et~al.(2010)Al~Atik, Abrahamson, Bommer, Scherbaum, Cotton
  and Kuehn}]{alatik2010variability}
\bibinfo{author}{Al~Atik, L.}, \bibinfo{author}{Abrahamson, N.},
  \bibinfo{author}{Bommer, J.J.}, \bibinfo{author}{Scherbaum, F.},
  \bibinfo{author}{Cotton, F.}, \bibinfo{author}{Kuehn, N.},
  \bibinfo{year}{2010}.
\newblock \bibinfo{title}{{The Variability of Ground-Motion Prediction Models
  and Its Components}}.
\newblock \bibinfo{journal}{Seismological Research Letters}
  \bibinfo{volume}{81}, \bibinfo{pages}{794--801}.
\newblock \DOIprefix\doi{10.1785/gssrl.81.5.794}.
\bibitem[{Arzabala et~al.(2026)Arzabala, Withers, Moschetti, Clements and
  McBrearty}]{arzabala2026nonergodic}
\bibinfo{author}{Arzabala, E.J.}, \bibinfo{author}{Withers, K.B.},
  \bibinfo{author}{Moschetti, M.P.}, \bibinfo{author}{Clements, T.},
  \bibinfo{author}{McBrearty, I.W.}, \bibinfo{year}{2026}.
\newblock \bibinfo{title}{Modeling nonergodic ground motions using graph neural
  networks}.
\newblock \bibinfo{journal}{Bulletin of the Seismological Society of America}
  \bibinfo{volume}{116}, \bibinfo{pages}{2155--2176}.
\newblock \DOIprefix\doi{10.1785/0120260030}.
\bibitem[{Bloemheuvel et~al.(2023)Bloemheuvel, van~den Hoogen, Jozinovi\'{c},
  Michelini and Atzmueller}]{bloemheuvel2023tiser}
\bibinfo{author}{Bloemheuvel, S.}, \bibinfo{author}{van~den Hoogen, J.},
  \bibinfo{author}{Jozinovi\'{c}, D.}, \bibinfo{author}{Michelini, A.},
  \bibinfo{author}{Atzmueller, M.}, \bibinfo{year}{2023}.
\newblock \bibinfo{title}{{Graph neural networks for multivariate time series
  regression with application to seismic data}}.
\newblock \bibinfo{journal}{International Journal of Data Science and
  Analytics} \bibinfo{volume}{16}, \bibinfo{pages}{317--332}.
\newblock \DOIprefix\doi{10.1007/s41060-022-00349-6}.
\bibitem[{Boore(2010)}]{boore2010orientation}
\bibinfo{author}{Boore, D.M.}, \bibinfo{year}{2010}.
\newblock \bibinfo{title}{{Orientation-Independent, Nongeometric-Mean Measures
  of Seismic Intensity from Two Horizontal Components of Motion}}.
\newblock \bibinfo{journal}{Bulletin of the Seismological Society of America}
  \bibinfo{volume}{100}, \bibinfo{pages}{1830--1835}.
\newblock \DOIprefix\doi{10.1785/0120090400}.
\bibitem[{Chen and Baker(2021)}]{chen2021community}
\bibinfo{author}{Chen, Y.}, \bibinfo{author}{Baker, J.W.},
  \bibinfo{year}{2021}.
\newblock \bibinfo{title}{Community detection in spatial correlation graphs:
  Application to non-stationary ground motion modeling}.
\newblock \bibinfo{journal}{Computers \& Geosciences} \bibinfo{volume}{154},
  \bibinfo{pages}{104779}.
\newblock \DOIprefix\doi{10.1016/j.cageo.2021.104779}.
\bibitem[{Clements et~al.(2024)Clements, Cochran, Baltay, Minson and
  Yoon}]{clements2024grapes}
\bibinfo{author}{Clements, T.}, \bibinfo{author}{Cochran, E.S.},
  \bibinfo{author}{Baltay, A.}, \bibinfo{author}{Minson, S.E.},
  \bibinfo{author}{Yoon, C.E.}, \bibinfo{year}{2024}.
\newblock \bibinfo{title}{{GRAPES: Earthquake Early Warning by Passing Seismic
  Vectors Through the Grapevine}}.
\newblock \bibinfo{journal}{Geophysical Research Letters} \bibinfo{volume}{51},
  \bibinfo{pages}{e2023GL107389}.
\newblock \DOIprefix\doi{10.1029/2023GL107389}.
\bibitem[{Dawood and Rodriguez-Marek(2013)}]{dawood2013path}
\bibinfo{author}{Dawood, H.M.}, \bibinfo{author}{Rodriguez-Marek, A.},
  \bibinfo{year}{2013}.
\newblock \bibinfo{title}{A {Method} for {Including} {Path} {Effects} in
  {Ground}-{Motion} {Prediction} {Equations}: {An} {Example} {Using} the {Mw}
  9.0 {Tohoku} {Earthquake} {Aftershocks}}.
\newblock \bibinfo{journal}{Bulletin of the Seismological Society of America}
  \bibinfo{volume}{103}, \bibinfo{pages}{1360--1372}.
\newblock \DOIprefix\doi{10.1785/0120120125}.
\bibitem[{van~den Ende and Ampuero(2020)}]{vandenende2020source}
\bibinfo{author}{van~den Ende, M.P.A.}, \bibinfo{author}{Ampuero, J.P.},
  \bibinfo{year}{2020}.
\newblock \bibinfo{title}{{Automated Seismic Source Characterization Using Deep
  Graph Neural Networks}}.
\newblock \bibinfo{journal}{Geophysical Research Letters} \bibinfo{volume}{47},
  \bibinfo{pages}{e2020GL088690}.
\newblock \DOIprefix\doi{10.1029/2020GL088690}.
\bibitem[{Hu et~al.(2020)Hu, Dong, Wang and Sun}]{hu2020hgt}
\bibinfo{author}{Hu, Z.}, \bibinfo{author}{Dong, Y.}, \bibinfo{author}{Wang,
  K.}, \bibinfo{author}{Sun, Y.}, \bibinfo{year}{2020}.
\newblock \bibinfo{title}{Heterogeneous graph transformer}, in:
  \bibinfo{booktitle}{Proceedings of The Web Conference 2020 (WWW '20)},
  \bibinfo{publisher}{ACM}. pp. \bibinfo{pages}{2704--2710}.
\newblock \DOIprefix\doi{10.1145/3366423.3380027}.
\bibitem[{Landwehr et~al.(2016)Landwehr, Kuehn, Scheffer and
  Abrahamson}]{landwehr2016nonergodic}
\bibinfo{author}{Landwehr, N.}, \bibinfo{author}{Kuehn, N.M.},
  \bibinfo{author}{Scheffer, T.}, \bibinfo{author}{Abrahamson, N.},
  \bibinfo{year}{2016}.
\newblock \bibinfo{title}{A {Nonergodic} {Ground}-{Motion} {Model} for
  {California} with {Spatially} {Varying} {Coefficients}}.
\newblock \bibinfo{journal}{Bulletin of the Seismological Society of America}
  \bibinfo{volume}{106}, \bibinfo{pages}{2574--2583}.
\newblock \DOIprefix\doi{10.1785/0120160118}.
\bibitem[{Lavrentiadis et~al.(2023)Lavrentiadis, Abrahamson, Kuehn, Bozorgnia,
  Goulet, Babič, Macedo, Dolšek, Gregor, Kottke, Lacour, Liu, Meng, Phung,
  Sung and Walling}]{lavrentiadis2023overview}
\bibinfo{author}{Lavrentiadis, G.}, \bibinfo{author}{Abrahamson, N.A.},
  \bibinfo{author}{Kuehn, N.M.}, \bibinfo{author}{Bozorgnia, Y.},
  \bibinfo{author}{Goulet, C.A.}, \bibinfo{author}{Babič, A.},
  \bibinfo{author}{Macedo, J.}, \bibinfo{author}{Dolšek, M.},
  \bibinfo{author}{Gregor, N.}, \bibinfo{author}{Kottke, A.R.},
  \bibinfo{author}{Lacour, M.}, \bibinfo{author}{Liu, C.},
  \bibinfo{author}{Meng, X.}, \bibinfo{author}{Phung, V.B.},
  \bibinfo{author}{Sung, C.H.}, \bibinfo{author}{Walling, M.},
  \bibinfo{year}{2023}.
\newblock \bibinfo{title}{Overview and introduction to development of
  non-ergodic earthquake ground-motion models}.
\newblock \bibinfo{journal}{Bulletin of Earthquake Engineering}
  \bibinfo{volume}{21}, \bibinfo{pages}{5121--5150}.
\newblock \DOIprefix\doi{10.1007/s10518-022-01485-x}.
\bibitem[{Liu et~al.(2025)Liu, Chen, Li, Fu and Cotton}]{liu2025hsl}
\bibinfo{author}{Liu, X.}, \bibinfo{author}{Chen, S.}, \bibinfo{author}{Li,
  X.}, \bibinfo{author}{Fu, L.}, \bibinfo{author}{Cotton, F.},
  \bibinfo{year}{2025}.
\newblock \bibinfo{title}{A hybrid symbolic learning approach for ground-motion
  model development}.
\newblock \bibinfo{journal}{Journal of Asian Earth Sciences}
  \bibinfo{volume}{281}, \bibinfo{pages}{106498}.
\newblock \DOIprefix\doi{10.1016/j.jseaes.2025.106498}.
\bibitem[{Loth and Baker(2013)}]{loth2013cross}
\bibinfo{author}{Loth, C.}, \bibinfo{author}{Baker, J.W.},
  \bibinfo{year}{2013}.
\newblock \bibinfo{title}{A spatial cross-correlation model of spectral
  accelerations at multiple periods}.
\newblock \bibinfo{journal}{Earthquake Engineering \& Structural Dynamics}
  \bibinfo{volume}{42}, \bibinfo{pages}{397--417}.
\newblock \DOIprefix\doi{10.1002/eqe.2212}.
\bibitem[{Loviknes et~al.(2026)Loviknes, von Specht, Lilienkamp, H\"{a}ndel,
  Zhu and Cotton}]{loviknes2026flatfile}
\bibinfo{author}{Loviknes, K.}, \bibinfo{author}{von Specht, S.},
  \bibinfo{author}{Lilienkamp, H.}, \bibinfo{author}{H\"{a}ndel, A.},
  \bibinfo{author}{Zhu, C.}, \bibinfo{author}{Cotton, F.},
  \bibinfo{year}{2026}.
\newblock \bibinfo{title}{Harmonization of {KiK-net} and {K-NET} ground-motion
  parameters and metadata: A flatfile of 950,000 three-component records
  spanning 29 years}.
\newblock \bibinfo{journal}{Seismica} \bibinfo{volume}{5}.
\newblock \DOIprefix\doi{10.26443/seismica.v5i1.1616}. \bibinfo{note}{published
  without conventional page numbering}.
\bibitem[{Pagani et~al.(2014)Pagani, Monelli, Weatherill, Danciu, Crowley,
  Silva, Henshaw, Butler, Nastasi, Panzeri, Simionato and
  Vigan{\`o}}]{pagani2014openquake}
\bibinfo{author}{Pagani, M.}, \bibinfo{author}{Monelli, D.},
  \bibinfo{author}{Weatherill, G.}, \bibinfo{author}{Danciu, L.},
  \bibinfo{author}{Crowley, H.}, \bibinfo{author}{Silva, V.},
  \bibinfo{author}{Henshaw, P.}, \bibinfo{author}{Butler, L.},
  \bibinfo{author}{Nastasi, M.}, \bibinfo{author}{Panzeri, L.},
  \bibinfo{author}{Simionato, M.}, \bibinfo{author}{Vigan{\`o}, D.},
  \bibinfo{year}{2014}.
\newblock \bibinfo{title}{{OpenQuake Engine}: An open hazard (and risk)
  software for the {Global Earthquake Model}}.
\newblock \bibinfo{journal}{Seismological Research Letters}
  \bibinfo{volume}{85}, \bibinfo{pages}{692--702}.
\newblock \DOIprefix\doi{10.1785/0220130087}.
\bibitem[{Schill and Bradley(2026)}]{schill2026postevent}
\bibinfo{author}{Schill, C.}, \bibinfo{author}{Bradley, B.A.},
  \bibinfo{year}{2026}.
\newblock \bibinfo{title}{Post-event ground motion estimation using graph
  neural networks}.
\newblock \bibinfo{journal}{Earthquake Spectra} \bibinfo{volume}{42},
  \bibinfo{pages}{e70094}.
\newblock \DOIprefix\doi{10.1002/esp4.70094}.
\bibitem[{Schlichtkrull et~al.(2018)Schlichtkrull, Kipf, Bloem, van~den Berg,
  Titov and Welling}]{schlichtkrull2018rgcn}
\bibinfo{author}{Schlichtkrull, M.}, \bibinfo{author}{Kipf, T.N.},
  \bibinfo{author}{Bloem, P.}, \bibinfo{author}{van~den Berg, R.},
  \bibinfo{author}{Titov, I.}, \bibinfo{author}{Welling, M.},
  \bibinfo{year}{2018}.
\newblock \bibinfo{title}{Modeling relational data with graph convolutional
  networks}, in: \bibinfo{booktitle}{The Semantic Web. ESWC 2018},
  \bibinfo{publisher}{Springer}. pp. \bibinfo{pages}{593--607}.
\newblock \DOIprefix\doi{10.1007/978-3-319-93417-4_38}.
\bibitem[{Stewart et~al.(2017)Stewart, Afshari and Goulet}]{stewart2017site}
\bibinfo{author}{Stewart, J.P.}, \bibinfo{author}{Afshari, K.},
  \bibinfo{author}{Goulet, C.A.}, \bibinfo{year}{2017}.
\newblock \bibinfo{title}{Non-{Ergodic} {Site} {Response} in {Seismic} {Hazard}
  {Analysis}}.
\newblock \bibinfo{journal}{Earthquake Spectra} \bibinfo{volume}{33},
  \bibinfo{pages}{1385--1414}.
\newblock \DOIprefix\doi{10.1193/081716eqs135m}.
\bibitem[{Strasser et~al.(2009)Strasser, Abrahamson and
  Bommer}]{strasser2009sigma}
\bibinfo{author}{Strasser, F.O.}, \bibinfo{author}{Abrahamson, N.A.},
  \bibinfo{author}{Bommer, J.J.}, \bibinfo{year}{2009}.
\newblock \bibinfo{title}{Sigma: Issues, insights, and challenges}.
\newblock \bibinfo{journal}{Seismological Research Letters}
  \bibinfo{volume}{80}, \bibinfo{pages}{40--56}.
\newblock \DOIprefix\doi{10.1785/gssrl.80.1.40}.
\bibitem[{Sung et~al.(2023)Sung, Abrahamson and Lacour}]{sung2023path}
\bibinfo{author}{Sung, C.H.}, \bibinfo{author}{Abrahamson, N.},
  \bibinfo{author}{Lacour, M.}, \bibinfo{year}{2023}.
\newblock \bibinfo{title}{Methodology for {Including} {Path} {Effects} {Due} to
  {3D} {Velocity} {Structure} in {Nonergodic} {Ground}-{Motion} {Models}}.
\newblock \bibinfo{journal}{Bulletin of the Seismological Society of America}
  \bibinfo{volume}{113}, \bibinfo{pages}{2144--2163}.
\newblock \DOIprefix\doi{10.1785/0120220252}.
\bibitem[{Sung et~al.(2024)Sung, Miyake, Abrahamson and
  Morikawa}]{sung2024japan}
\bibinfo{author}{Sung, C.H.}, \bibinfo{author}{Miyake, H.},
  \bibinfo{author}{Abrahamson, N.}, \bibinfo{author}{Morikawa, N.},
  \bibinfo{year}{2024}.
\newblock \bibinfo{title}{Nonergodic {Ground}-{Motion} {Models} for
  {Subduction} {Zone} and {Crustal} {Earthquakes} in {Japan}}.
\newblock \bibinfo{journal}{Bulletin of the Seismological Society of America}
  \bibinfo{volume}{114}, \bibinfo{pages}{1717--1738}.
\newblock \DOIprefix\doi{10.1785/0120230258}.
\bibitem[{Sung et~al.(2025)Sung, Morikawa, Iwaki, Abrahamson and
  Miyake}]{sung2025simulation}
\bibinfo{author}{Sung, C.H.}, \bibinfo{author}{Morikawa, N.},
  \bibinfo{author}{Iwaki, A.}, \bibinfo{author}{Abrahamson, N.},
  \bibinfo{author}{Miyake, H.}, \bibinfo{year}{2025}.
\newblock \bibinfo{title}{Ground-{Motion} {Models} {Incorporating} {Nonergodic}
  {Effects} from {3D} {Numerical} {Simulations} in {Japan}}.
\newblock \bibinfo{journal}{Bulletin of the Seismological Society of America}
  \bibinfo{volume}{115}, \bibinfo{pages}{1852--1875}.
\newblock \DOIprefix\doi{10.1785/0120240239}.
\bibitem[{Trappolini et~al.(2025)Trappolini, Oliveti, Faenza, Jozinovi\'{c} and
  Michelini}]{trappolini2025masked}
\bibinfo{author}{Trappolini, D.}, \bibinfo{author}{Oliveti, I.},
  \bibinfo{author}{Faenza, L.}, \bibinfo{author}{Jozinovi\'{c}, D.},
  \bibinfo{author}{Michelini, A.}, \bibinfo{year}{2025}.
\newblock \bibinfo{title}{Masked graph neural network for rapid ground motion
  prediction in {Italy}}.
\newblock \bibinfo{journal}{Seismica} \bibinfo{volume}{4}.
\newblock \DOIprefix\doi{10.26443/seismica.v4i2.1655}. \bibinfo{note}{published
  without conventional page numbering}.
\bibitem[{Wang et~al.(2019)Wang, Ji, Shi, Wang, Ye, Cui and Yu}]{wang2019han}
\bibinfo{author}{Wang, X.}, \bibinfo{author}{Ji, H.}, \bibinfo{author}{Shi,
  C.}, \bibinfo{author}{Wang, B.}, \bibinfo{author}{Ye, Y.},
  \bibinfo{author}{Cui, P.}, \bibinfo{author}{Yu, P.S.}, \bibinfo{year}{2019}.
\newblock \bibinfo{title}{Heterogeneous graph attention network}, in:
  \bibinfo{booktitle}{The World Wide Web Conference (WWW '19)},
  \bibinfo{publisher}{ACM}. pp. \bibinfo{pages}{2022--2032}.
\newblock \DOIprefix\doi{10.1145/3308558.3313562}.
\bibitem[{Xie and Ma(2022)}]{xie2022basin}
\bibinfo{author}{Xie, Z.}, \bibinfo{author}{Ma, W.}, \bibinfo{year}{2022}.
\newblock \bibinfo{title}{Basin effect quantitation of four deep basins in
  {Japan} to explain the gap between empirical and numerical basin-depth effect
  models}.
\newblock \bibinfo{journal}{Earthquake Engineering \& Structural Dynamics}
  \bibinfo{volume}{51}, \bibinfo{pages}{3047--3068}.
\newblock \DOIprefix\doi{10.1002/eqe.3712}.
\bibitem[{Zhang et~al.(2022)Zhang, Reichard-Flynn, Zhang, Hirn and
  Lin}]{zhang2022source}
\bibinfo{author}{Zhang, X.}, \bibinfo{author}{Reichard-Flynn, W.},
  \bibinfo{author}{Zhang, M.}, \bibinfo{author}{Hirn, M.},
  \bibinfo{author}{Lin, Y.}, \bibinfo{year}{2022}.
\newblock \bibinfo{title}{{Spatiotemporal Graph Convolutional Networks for
  Earthquake Source Characterization}}.
\newblock \bibinfo{journal}{Journal of Geophysical Research: Solid Earth}
  \bibinfo{volume}{127}, \bibinfo{pages}{e2022JB024401}.
\newblock \DOIprefix\doi{10.1029/2022JB024401}.
\bibitem[{Zhao et~al.(2016c)Zhao, Jiang, Shi, Xing, Huang, Hou, Zhang, Yu, Lan,
  Rhoades, Somerville, Irikura and Fukushima}]{zhao2016slab}
\bibinfo{author}{Zhao, J.X.}, \bibinfo{author}{Jiang, F.},
  \bibinfo{author}{Shi, P.}, \bibinfo{author}{Xing, H.},
  \bibinfo{author}{Huang, H.}, \bibinfo{author}{Hou, R.},
  \bibinfo{author}{Zhang, Y.}, \bibinfo{author}{Yu, P.}, \bibinfo{author}{Lan,
  X.}, \bibinfo{author}{Rhoades, D.A.}, \bibinfo{author}{Somerville, P.G.},
  \bibinfo{author}{Irikura, K.}, \bibinfo{author}{Fukushima, Y.},
  \bibinfo{year}{2016c}.
\newblock \bibinfo{title}{Ground-motion prediction equations for subduction
  slab earthquakes in {Japan} using site class and simple geometric attenuation
  functions}.
\newblock \bibinfo{journal}{Bulletin of the Seismological Society of America}
  \bibinfo{volume}{106}, \bibinfo{pages}{1535--1551}.
\newblock \DOIprefix\doi{10.1785/0120150056}.
\bibitem[{Zhao et~al.(2016b)Zhao, Liang, Jiang, Xing, Zhu, Hou, Zhang, Lan,
  Rhoades, Irikura, Fukushima and Somerville}]{zhao2016interface}
\bibinfo{author}{Zhao, J.X.}, \bibinfo{author}{Liang, X.},
  \bibinfo{author}{Jiang, F.}, \bibinfo{author}{Xing, H.},
  \bibinfo{author}{Zhu, M.}, \bibinfo{author}{Hou, R.}, \bibinfo{author}{Zhang,
  Y.}, \bibinfo{author}{Lan, X.}, \bibinfo{author}{Rhoades, D.A.},
  \bibinfo{author}{Irikura, K.}, \bibinfo{author}{Fukushima, Y.},
  \bibinfo{author}{Somerville, P.G.}, \bibinfo{year}{2016b}.
\newblock \bibinfo{title}{Ground-motion prediction equations for subduction
  interface earthquakes in {Japan} using site class and simple geometric
  attenuation functions}.
\newblock \bibinfo{journal}{Bulletin of the Seismological Society of America}
  \bibinfo{volume}{106}, \bibinfo{pages}{1518--1534}.
\newblock \DOIprefix\doi{10.1785/0120150034}.
\bibitem[{Zhao et~al.(2016a)Zhao, Zhou, Zhou, Zhao, Zhang, Zhang, Gao, Lan,
  Rhoades, Fukushima, Somerville and Irikura}]{zhao2016crust}
\bibinfo{author}{Zhao, J.X.}, \bibinfo{author}{Zhou, S.},
  \bibinfo{author}{Zhou, J.}, \bibinfo{author}{Zhao, C.},
  \bibinfo{author}{Zhang, H.}, \bibinfo{author}{Zhang, Y.},
  \bibinfo{author}{Gao, P.}, \bibinfo{author}{Lan, X.},
  \bibinfo{author}{Rhoades, D.}, \bibinfo{author}{Fukushima, Y.},
  \bibinfo{author}{Somerville, P.G.}, \bibinfo{author}{Irikura, K.},
  \bibinfo{year}{2016a}.
\newblock \bibinfo{title}{Ground-motion prediction equations for shallow
  crustal and upper-mantle earthquakes in {Japan} using site class and simple
  geometric attenuation functions}.
\newblock \bibinfo{journal}{Bulletin of the Seismological Society of America}
  \bibinfo{volume}{106}, \bibinfo{pages}{1552--1569}.
\newblock \DOIprefix\doi{10.1785/0120150063}.
\bibitem[{Zhou et~al.(2020)Zhou, Cui, Hu, Zhang, Yang, Liu, Wang, Li and
  Sun}]{zhou2020review}
\bibinfo{author}{Zhou, J.}, \bibinfo{author}{Cui, G.}, \bibinfo{author}{Hu,
  S.}, \bibinfo{author}{Zhang, Z.}, \bibinfo{author}{Yang, C.},
  \bibinfo{author}{Liu, Z.}, \bibinfo{author}{Wang, L.}, \bibinfo{author}{Li,
  C.}, \bibinfo{author}{Sun, M.}, \bibinfo{year}{2020}.
\newblock \bibinfo{title}{Graph neural networks: A review of methods and
  applications}.
\newblock \bibinfo{journal}{AI Open} \bibinfo{volume}{1},
  \bibinfo{pages}{57--81}.
\newblock \DOIprefix\doi{10.1016/j.aiopen.2021.01.001}.
\bibitem[{Zhu et~al.(2026)Zhu, Kwak, Pilz, Haendel, Xie, Kawase and
  Cotton}]{zhu2026openamp}
\bibinfo{author}{Zhu, C.}, \bibinfo{author}{Kwak, D.y.}, \bibinfo{author}{Pilz,
  M.}, \bibinfo{author}{Haendel, A.}, \bibinfo{author}{Xie, J.},
  \bibinfo{author}{Kawase, H.}, \bibinfo{author}{Cotton, F.},
  \bibinfo{year}{2026}.
\newblock \bibinfo{title}{{OpenAmp}: An open-source site amplification database
  to unlock the potential of machine learning}.
\newblock \bibinfo{journal}{Earthquake Spectra} \bibinfo{volume}{42},
  \bibinfo{pages}{e70054}.
\newblock \DOIprefix\doi{10.1002/esp4.70054}.
\bibitem[{Zhu et~al.(2021)Zhu, Weatherill, Cotton, Pilz, Kwak and
  Kawase}]{zhu2021site}
\bibinfo{author}{Zhu, C.}, \bibinfo{author}{Weatherill, G.},
  \bibinfo{author}{Cotton, F.}, \bibinfo{author}{Pilz, M.},
  \bibinfo{author}{Kwak, D.Y.}, \bibinfo{author}{Kawase, H.},
  \bibinfo{year}{2021}.
\newblock \bibinfo{title}{An open-source site database of strong-motion
  stations in {Japan}: {K-NET} and {KiK-net} (v1.0.0)}.
\newblock \bibinfo{journal}{Earthquake Spectra} \bibinfo{volume}{37},
  \bibinfo{pages}{2126--2149}.
\newblock \DOIprefix\doi{10.1177/8755293020988028}.

\end{thebibliography}

\clearpage
\onecolumn
\setcounter{section}{0}\setcounter{figure}{0}\setcounter{table}{0}\setcounter{equation}{0}
\renewcommand{\thesection}{S\arabic{section}}
\renewcommand{\thesubsection}{S\arabic{section}.\arabic{subsection}}
\renewcommand{\thefigure}{S\arabic{figure}}
\renewcommand{\thetable}{S\arabic{table}}
\renewcommand{\theequation}{S\arabic{equation}}
\begin{center}
{\Large\bfseries Supplementary Material}
\end{center}
\vspace{1em}
\suppressfloats[t]
\section{Data partition and training}
\label{S-sec:S-training}

\begin{figure}[pos=htbp]\centering
\includegraphics[width=\linewidth,height=.75\textheight,keepaspectratio]{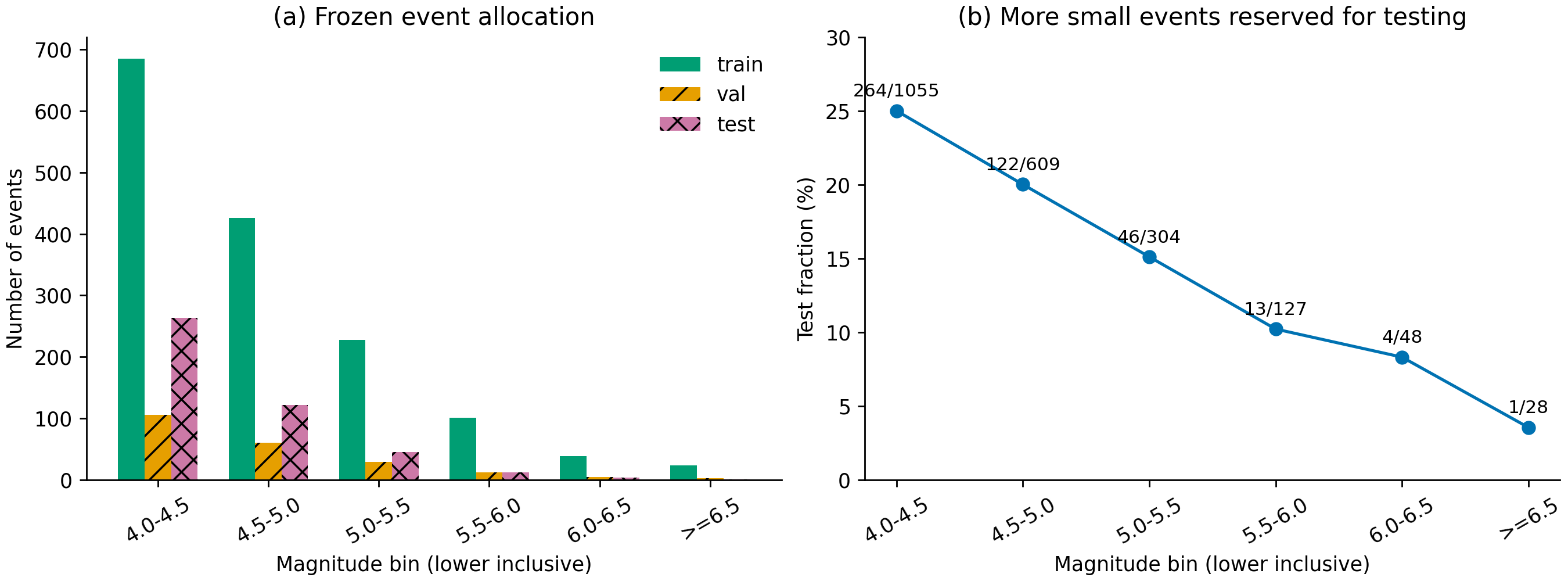}%
\caption{Magnitude-stratified event allocation. Left: numbers of training, validation and test earthquakes in each magnitude bin. Right: realized test fractions.}\label{S-fig:allocation}\end{figure}

The 2,171 earthquakes were divided into training, validation and test sets by magnitude-stratified random sampling (\figref{S-fig:allocation}). The target test fraction decreases from 25\% in the lowest magnitude bin to 5\% in the highest, so most of the scarce large earthquakes are retained for model development.

\begin{table}[!htbp]\centering\small
\caption{Dataset partition and evaluation subsets.}
\label{S-tab:data}
\begin{tabular}{lrrr}\toprule
Subset & Earthquakes & Records / pairs & Stations\\\midrule
Training & 1,503 & 38,437 & 83\\
Validation & 218 & 5,433 & 83\\
Test & 450 & 10,749 & 83\\
Total & 2,171 & 54,619 & 83\\\midrule
Test subset supported by Zhao et al. (2016) & 36 & 742 & ---\\
Deep--shallow station pairs & 203 & 16 station pairs & 20\\
Pairs with at least 20 earthquakes & 188 & 4 station pairs & 8\\\bottomrule
\end{tabular}
\end{table}

\begin{figure}[pos=htbp]\centering
\includegraphics[width=\linewidth,height=.75\textheight,keepaspectratio]{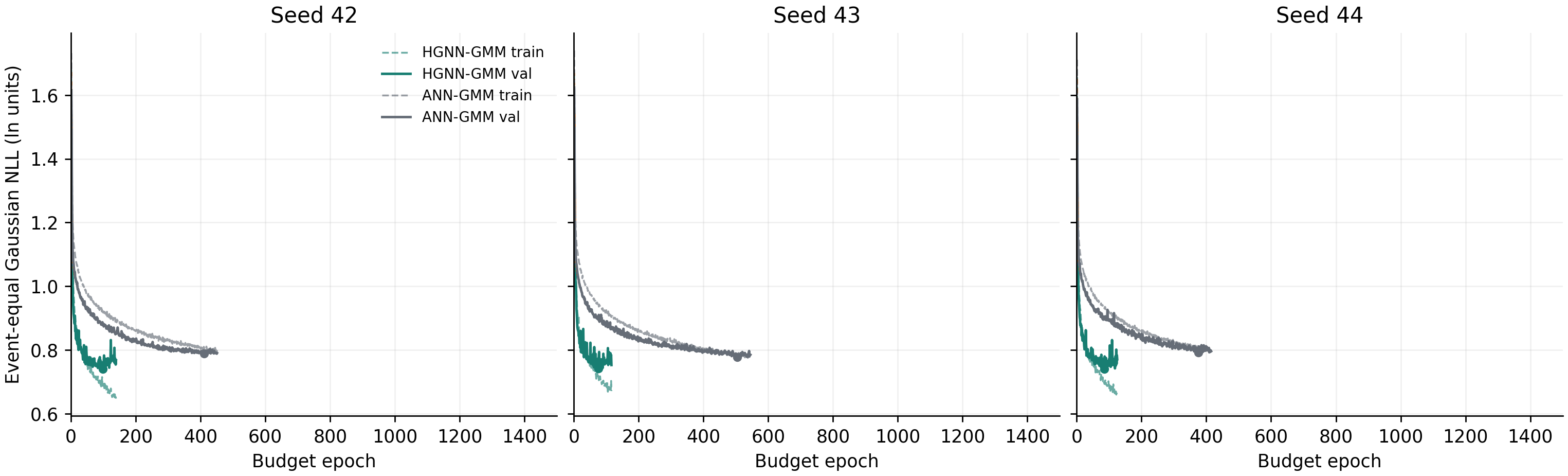}%
\caption{Training (dashed) and validation (solid) NLL for HGNN-GMM and the ANN. Points mark the validation minima. Each panel corresponds to one random seed.}\label{S-fig:training}\end{figure}

Each model was trained with three random seeds, and the epoch with the lowest validation NLL was selected (Table~\ref{S-tab:training}). The best epochs were 76--99 for HGNN-GMM and 375--505 for the ANN (\figref{S-fig:training}).

Random seeds did not affect the comparison. Across the three seeds, the seed-to-seed standard deviation of the common-subset RMSE was 0.006--0.029 for the four intensity measures in Figure~\ref{fig:residuals}, and the accuracy comparison in Figure~\ref{fig:period-performance} uses seed-averaged scores. At PGA the worst HGNN-GMM seed (0.514) remained below the best ANN seed (0.521), and at SA(0.2~s) the corresponding values were 0.553 and 0.605. At SA(1~s) and SA(5~s) the seed ranges of the two models overlap, and the difference between the models there is of the same order as the seed scatter.

\begin{table}[!htbp]\centering\small
\caption{Training summary for each model and seed. The best epoch has the lowest validation NLL; training stopped 40 epochs later. Validation NLL is in natural-log units.}
\label{S-tab:training}
\begin{tabular}{lrrrr}\toprule
Model & Seed & Best epoch & Stop epoch & Validation NLL\\\midrule
HGNN-GMM & 42 & 99 & 139 & 0.74019\\
ANN-GMM & 42 & 411 & 451 & 0.78815\\
HGNN-GMM & 43 & 76 & 116 & 0.74163\\
ANN-GMM & 43 & 505 & 545 & 0.77800\\
HGNN-GMM & 44 & 85 & 125 & 0.74058\\
ANN-GMM & 44 & 375 & 415 & 0.79200\\
\bottomrule\end{tabular}
\end{table}

\FloatBarrier

\section{Implementation of the Zhao et al. (2016) models}
\label{S-sec:S-zhao}

The Zhao et al. (2016) models were applied according to the tectonic class of each earthquake in the flatfile: the interface model for subduction interface earthquakes \citep{zhao2016interface}, the shallow-crustal and upper-mantle models for crustal and upper-mantle earthquakes \citep{zhao2016crust}, and the intraslab model for subduction intraslab earthquakes \citep{zhao2016slab}. All models were computed with the OpenQuake engine \citep{pagani2014openquake}. Earthquakes without a tectonic class were excluded.

Records were retained within the following ranges: interface, $5\leq\Mw\leq9$ and $0\leq Z_{\mathrm{tor}}\leq50$~km; shallow crust, $5\leq\Mw\leq7.3$ and $0\leq Z_{\mathrm{tor}}\leq25$~km; intraslab, $5\leq\Mw\leq7.92$ and $0\leq Z_{\mathrm{tor}}\leq200$~km; upper mantle, $5\leq\Mw\leq7$ and $25\leq Z_{\mathrm{tor}}\leq60$~km. All records satisfy $0<\Rrup\leq300$~km; for the crustal and upper-mantle models, the maximum distance is further limited to $\min[300,\,124+(\Mw-5)(300-124)/(7.3-5)]$~km. Magnitude, rake, $\Rrup$ and $Z_{\mathrm{tor}}$ were taken from the flatfile, sites were classified by $\Vs$, and the volcanic path distance was set to zero. Predicted means in $\ln(g)$ were converted to m/s$^2$.

The resulting common subset contains 36 test earthquakes and 742 records. All four models provide PGA and 25 SA periods from 0.01 to 5~s, giving 26 common outputs. Table~\ref{S-tab:source-common} lists the RMSE of the three models for each tectonic class.

\begin{table}[!htbp]\centering\small
\caption{Event-equal RMSE on the common subset by tectonic class. Neural-model scores average three training runs.}
\label{S-tab:source-common}
\begin{tabular}{lrrrrr}\toprule
Source class & Events & Records & HGNN & ANN & Zhao\\\midrule
Active shallow crust & 11 & 173 & 0.7186 & 0.7549 & 0.8149\\
Subduction interface & 9 & 177 & 0.4446 & 0.4831 & 0.9233\\
Subduction intraslab & 14 & 357 & 0.4730 & 0.5182 & 1.1853\\
Upper mantle & 2 & 35 & 0.7321 & 0.7117 & 0.9844\\
\bottomrule\end{tabular}
\end{table}
\FloatBarrier

\section{Residual diagnostics}

Table~\ref{S-tab:pga} lists the full-test-set PGA residual components of both models for seed~42, whereas main-text Figure~\ref{fig:residuals} uses the common subset. Sample standard deviations of fitted random effects are smaller than the corresponding REML components because the estimates are shrunk toward zero. For example, on the full test set, the HGNN-GMM sample standard deviation of $\delta S2S_s$ for PGA is 0.107, whereas the REML estimate of $\sS$ is 0.117.

\begin{figure}[pos=htbp]\centering
\includegraphics[width=\linewidth,height=.75\textheight,keepaspectratio]{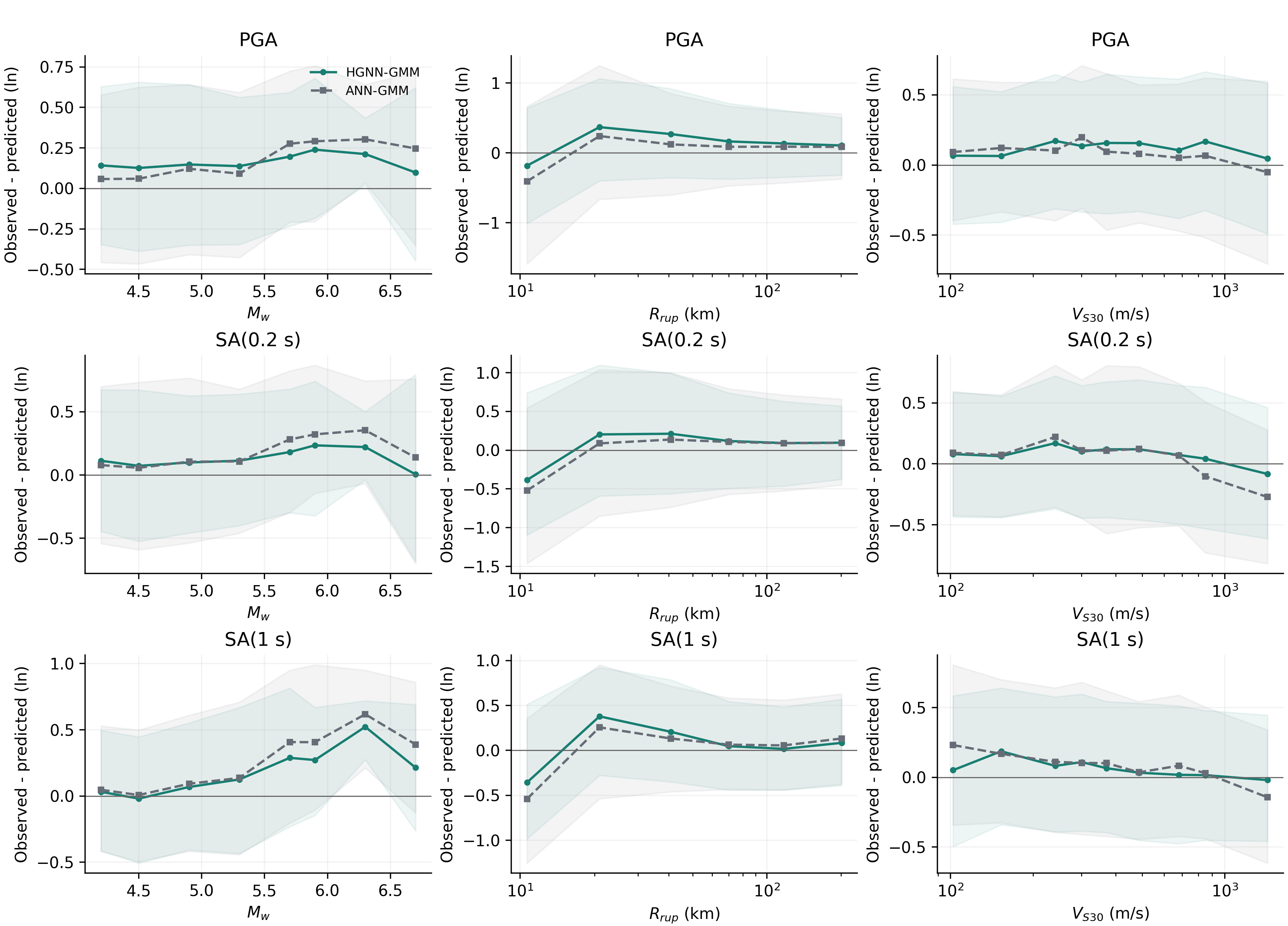}%
\caption{Residuals of HGNN-GMM and the ANN against magnitude, rupture distance and $\Vs$ for PGA, SA(0.2~s) and SA(1~s). Lines show binned means, and shading shows the 16th--84th percentiles of records in each bin.}\label{S-fig:trends}\end{figure}

\begin{figure}[pos=htbp]\centering
\includegraphics[width=\linewidth,height=.75\textheight,keepaspectratio]{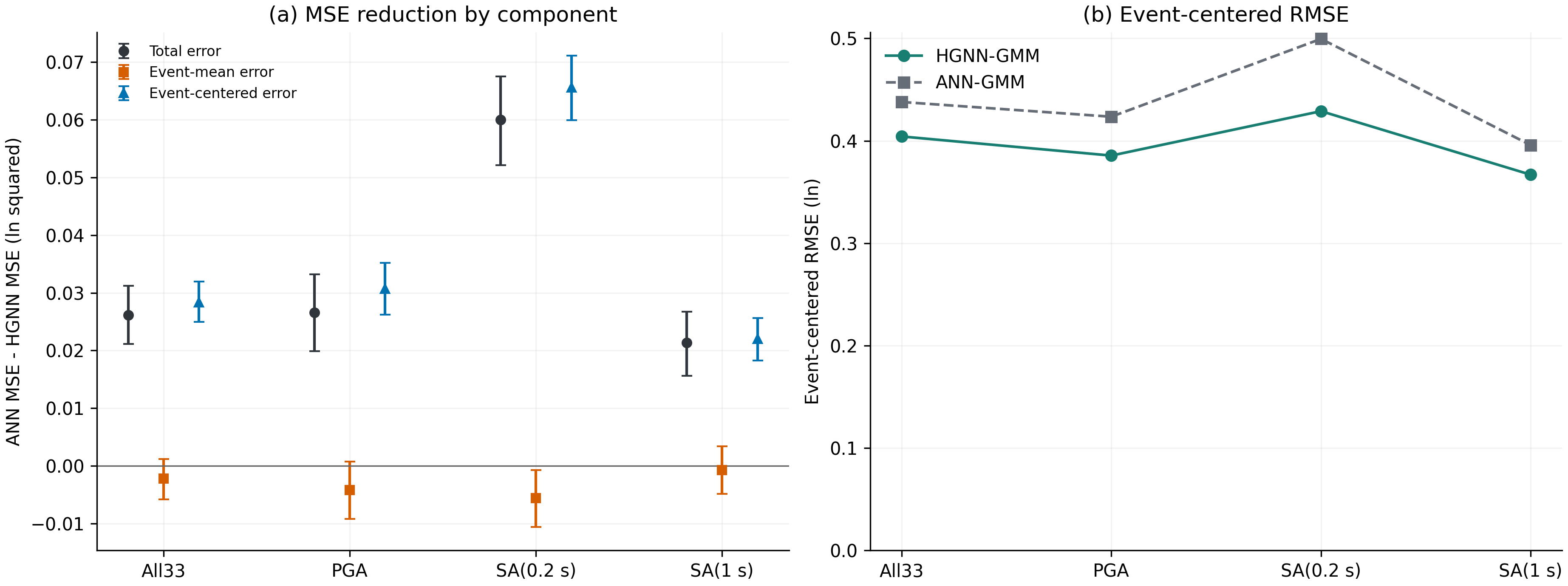}%
\caption{(a) Reduction in mean squared error from the ANN to HGNN-GMM, decomposed into event-mean and event-centered parts, with 95\% bootstrap intervals. (b) Event-centered RMSE of both models. Scores average three training runs.}\label{S-fig:identity}\end{figure}

\figref{S-fig:trends} shows binned residuals against magnitude, rupture distance and $\Vs$, and \figref{S-fig:identity} shows the decomposition of the error into event-mean and event-centered parts (main-text Eq.~\ref{eq:identity}).

\begin{table}[!htbp]\centering\small
\caption{PGA residual components on the full test set for seed~42 (natural-log units). $\phi^2=\sS^2+\sR^2$, $\sigma^2=\tau^2+\phi^2$, and $b$ is the fitted intercept.}
\label{S-tab:pga}
\begin{tabular}{lrrrrrr}\toprule
Model & $\sigma$ & $\tau$ & $\phi$ & $\sS$ & $\sR$ & $b$\\\midrule
HGNN-GMM & 0.5315 & 0.3330 & 0.4143 & 0.1165 & 0.3976 & 0.0222\\
ANN-GMM & 0.5834 & 0.3296 & 0.4814 & 0.2395 & 0.4176 & -0.0482\\
\bottomrule\end{tabular}
\end{table}

\FloatBarrier

\section{Additional spatial predictions}

\begin{figure}[pos=htbp]\centering
\includegraphics[width=\linewidth,height=.75\textheight,keepaspectratio]{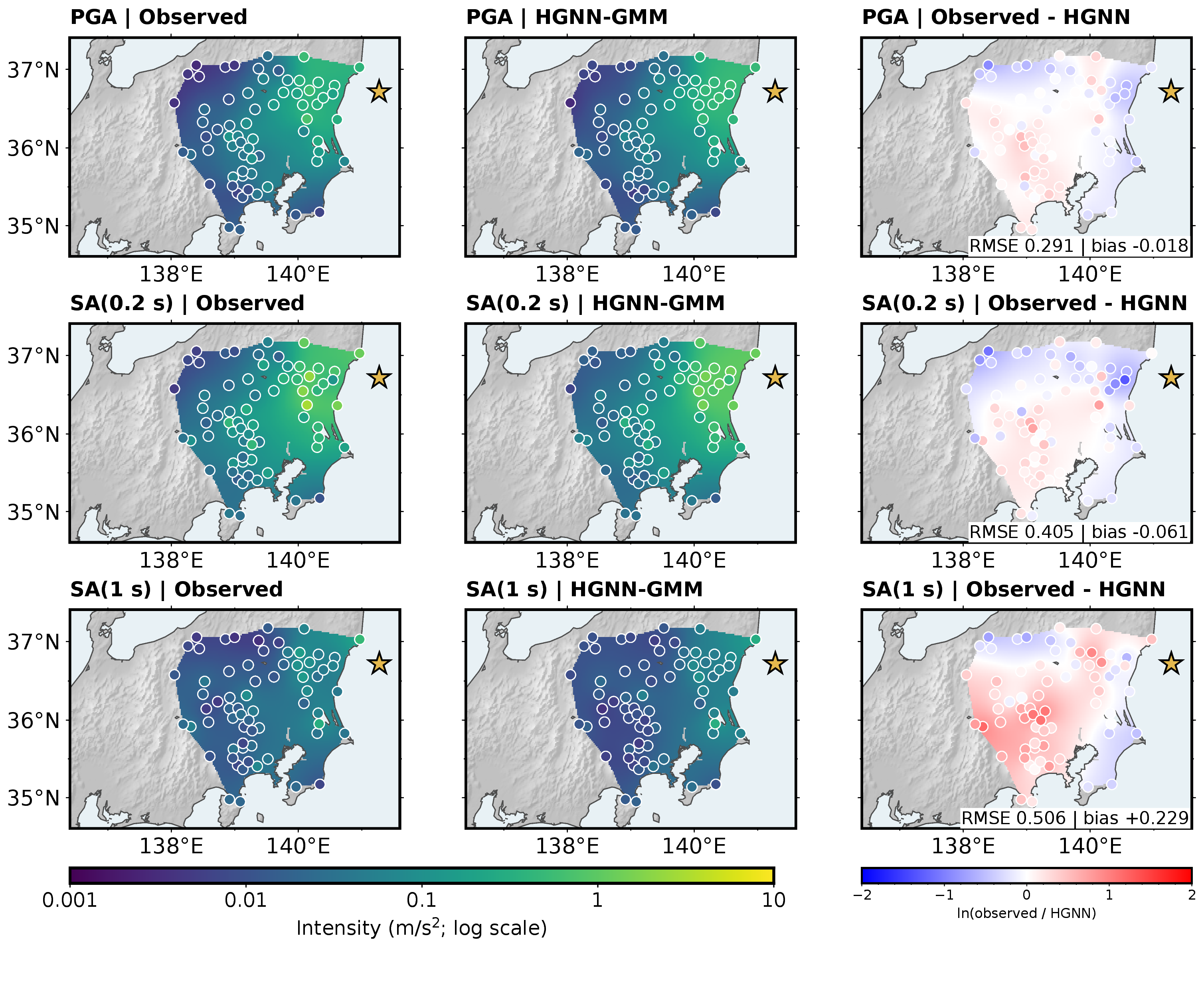}%
\caption{Spatial predictions for the interface earthquake 20090201065200 ($\Mw=5.7$, depth 47~km, 67 records). Columns show observations, HGNN-GMM medians and observed-minus-predicted log residuals; rows show PGA, SA(0.2~s) and SA(1~s). Gold stars mark the epicenter.}\label{S-fig:case-interface}\end{figure}

\begin{figure}[pos=htbp]\centering
\includegraphics[width=\linewidth,height=.75\textheight,keepaspectratio]{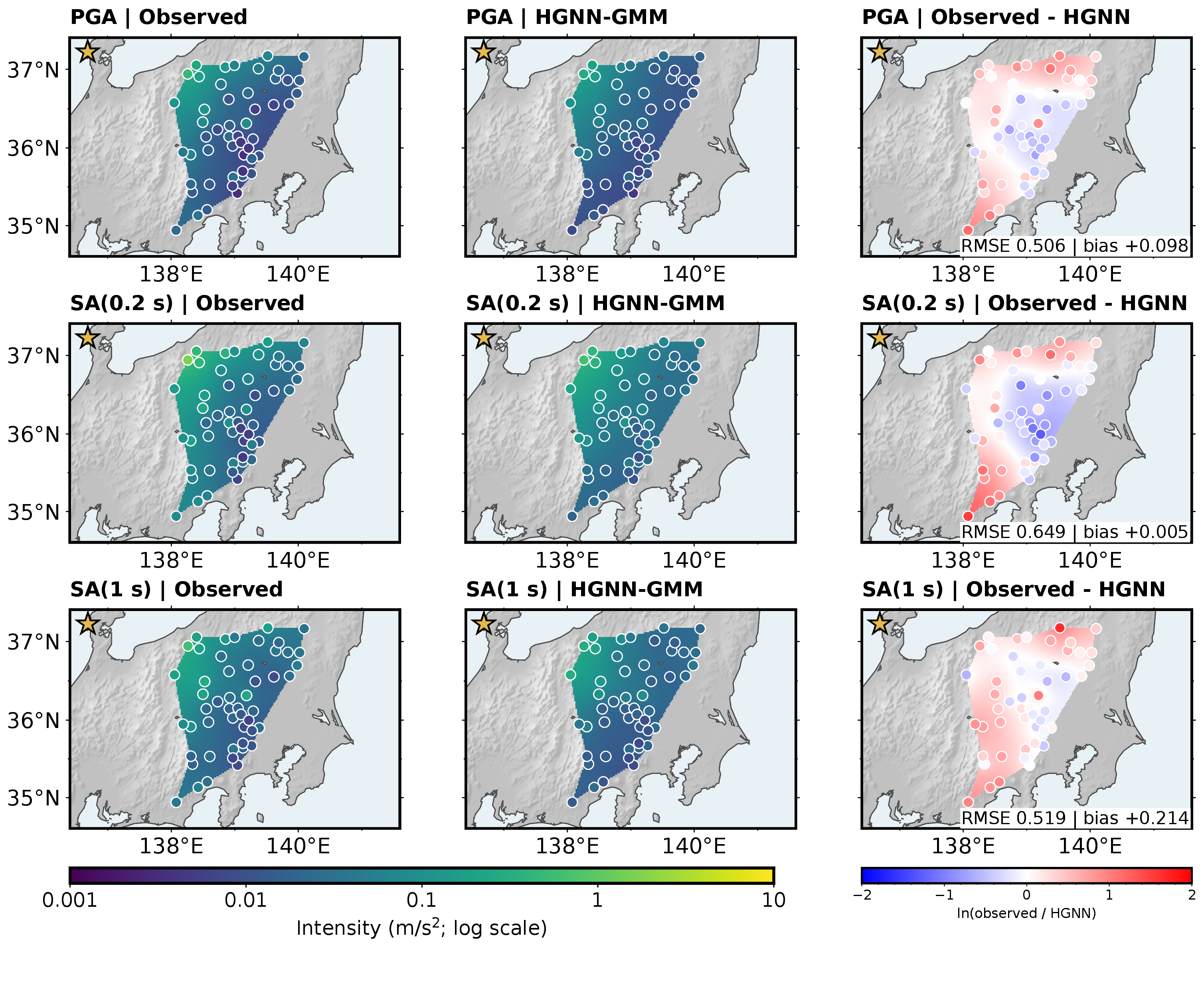}%
\caption{Spatial predictions for the largest test earthquake 20070325094200 ($\Mw=6.7$, depth 11~km, 50 records), with the same layout as \figref{S-fig:case-interface}. Gold stars mark the epicenter.}\label{S-fig:case-largest}\end{figure}

Figures~\ref{S-fig:case-interface} and \ref{S-fig:case-largest} show the interface test earthquake and the largest test earthquake, using the same layout and color scales as main-text Figure~\ref{fig:spatial}.

\FloatBarrier

\section{Homogeneous graph comparison}

\begin{figure}[pos=htbp]\centering
\includegraphics[width=\linewidth,height=.75\textheight,keepaspectratio]{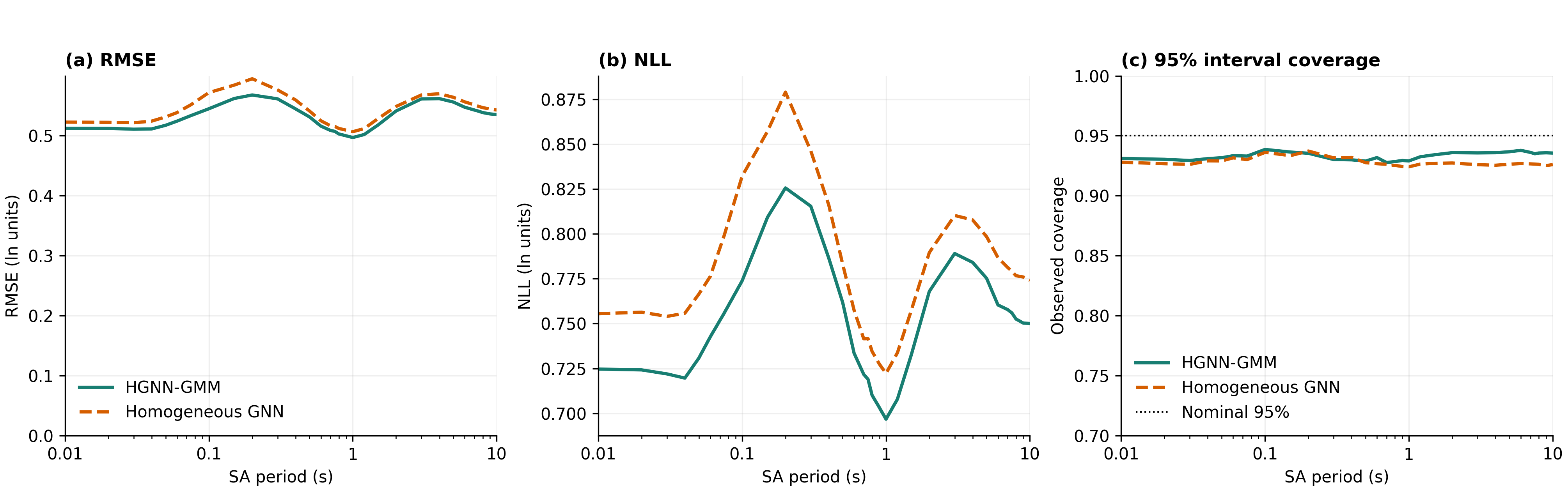}%
\caption{(a) RMSE, (b) NLL and (c) 95\% interval coverage versus period for the retrained HGNN-GMM and the homogeneous graph model, averaged over three training runs.}\label{S-fig:homo-performance}\end{figure}

Table~\ref{S-tab:discussion} and \figref{S-fig:homo-performance} summarize the prediction performance of HGNN-GMM and the homogeneous graph model described in main-text Section~\ref{sec:discussion}. Both models were retrained with the same seeds, inputs and training settings.

\begin{table}[!htbp]\centering\small
\caption{Prediction performance of the retrained HGNN-GMM and the homogeneous graph model on the full test set, averaged over three training runs.}
\label{S-tab:discussion}
\begin{tabular}{lrrrr}\toprule
Model & RMSE & NLL & CRPS & Coverage (\%)\\\midrule
HGNN (retrained) & 0.5296 & 0.7482 & 0.2907 & 93.27\\
Homogeneous GNN & 0.5411 & 0.7775 & 0.2969 & 92.79\\
\bottomrule\end{tabular}
\end{table}

\FloatBarrier

\section{Station-pair holdout experiments}

\begin{figure}[pos=htbp]\centering
\includegraphics[width=\linewidth,height=.75\textheight,keepaspectratio]{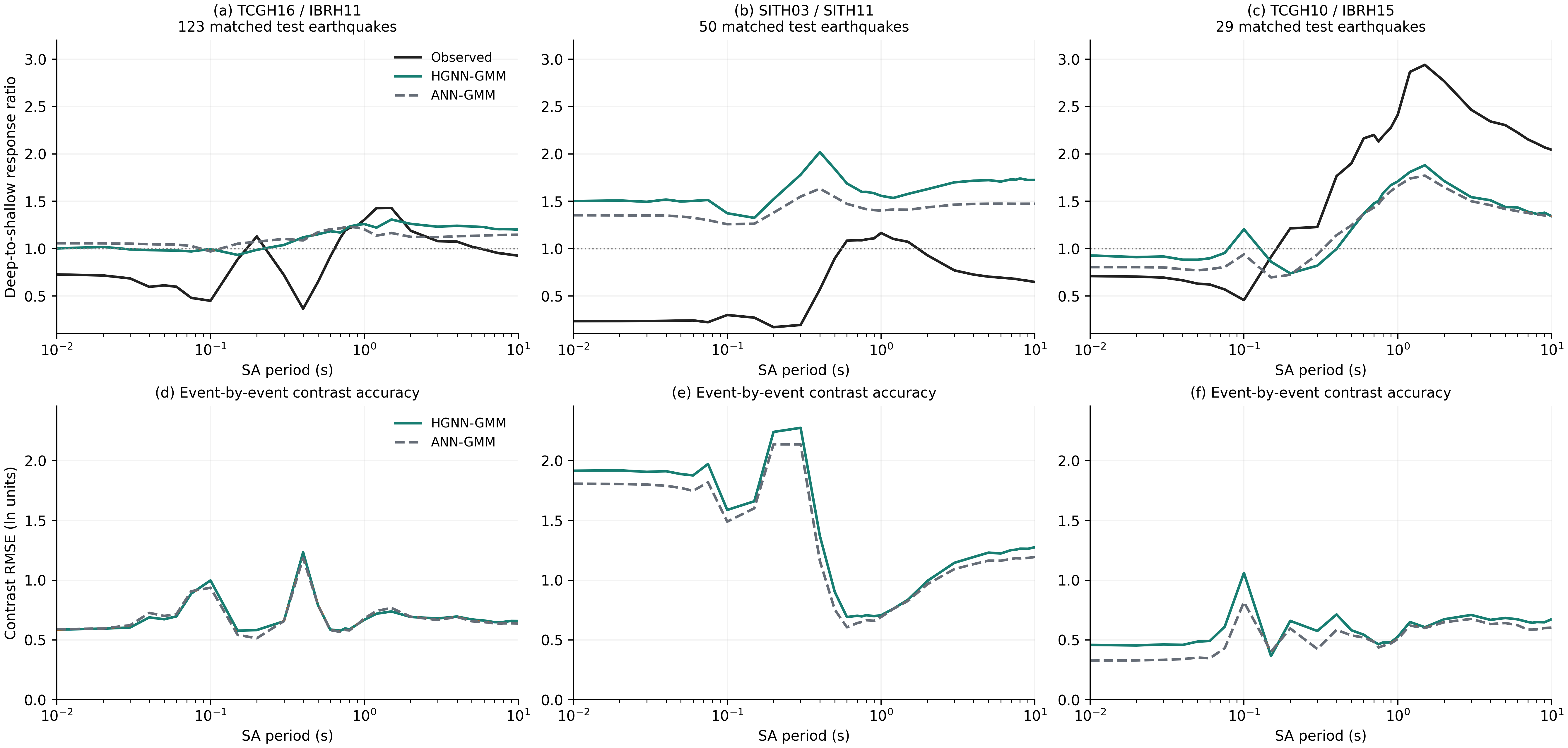}%
\caption{Deep--shallow responses of the three withheld station pairs. Top: geometric mean deep-to-shallow SA ratios of observations and predictions. Bottom: eventwise log-contrast RMSE. (a, d) TCGH16/IBRH11, 123 matched test earthquakes; (b, e) SITH03/SITH11, 50 earthquakes; (c, f) TCGH10/IBRH15, 29 earthquakes. Model results average three training runs.}\label{S-fig:holdout}\end{figure}

\figref{S-fig:holdout} shows the results of the three holdout experiments described in main-text Section~\ref{sec:holdout}. In each experiment, the two stations were excluded from training, validation and the neighborhood graph, and HGNN-GMM and the ANN were retrained with three random seeds.

\FloatBarrier

\end{document}